\documentclass[aps,prd,onecolumn,amsmath,amsfonts,amssymb,groupedaddress,nofootinbib,nobalancelastpage,floatfix,secnumarabic,superscriptaddress,secnumarabic,preprintnumbers]{revtex4-2}

\pdfoutput=1
\usepackage{epsfig, graphicx, slashed,xspace}
\usepackage[dvipsnames,table]{xcolor}
\usepackage[utf8]{inputenc}
\usepackage[T1]{fontenc}

\usepackage{soul}
\usepackage[normalem]{ulem}
\usepackage{diagbox}
\usepackage{booktabs}
\usepackage{multirow}
\usepackage{setspace}
\usepackage{float}
\usepackage{subcaption}

\usepackage{hyperref}
\usepackage{cleveref}
\usepackage[a4paper,left=1.1in,right=1.1in,top=1.2in,bottom=1.2in]{geometry}

\renewcommand{\arraystretch}{1.3}

\usepackage{placeins}

\usepackage{caption}

\hypersetup{colorlinks=true,linkcolor=Maroon,citecolor=ForestGreen,filecolor=ForestGreen,urlcolor=ForestGreen}

\newcommand{\mg}{\textsc{MadGraph5\_aMC@NLO}\xspace}
\newcommand{\pythiaN}{\textsc{Pythia8}\xspace}
\newcommand{\pythia}{\textsc{Pythia6}\xspace}
\newcommand{\whizard}{\textsc{Whizard3}\xspace}

\newcommand{\xgboost}{\textsc{XGBoost}\xspace}
\newcommand{\ab}{{$\rm{ab}^{-1}$}\xspace}
\newcommand{\eebs}{$Z(e^+e^-)H(bs)$\xspace}
\newcommand{\mumubs}{$Z(\mu^+\mu^-)H(bs)$\xspace}
\newcommand{\nunubs}{$Z(\nu\bar{\nu})H(bs)$\xspace}
\newcommand{\qqbs}{$Z(q\bar{q})H(bs)$\xspace}
\newcommand{\tautaubs}{$Z(\tau^+\tau^-)H(bs)$\xspace}
\newcommand{\gev}{\ensuremath{\text{GeV}}\xspace}

\newcommand{\fr}{\textsc{FeynRules}\xspace}

\newcommand{\lsim}{\;\raisebox{-0.9ex}
          {$\textstyle\stackrel{\textstyle<}{\sim}$}\;}

\makeatletter\def\l@subsubsection#1#2{}\makeatother
\usepackage{orcidlink}

\usepackage{xcolor}

\begin{document}

\title{Hunting for quark flavour violating decay $H(125) \to b \, s$ at the FCC-ee}

\author{Aman Desai \orcidlink{0000-0003-2631-9696}}\email{aman.desai@adelaide.edu.au}
\affiliation{Department of Physics, Adelaide University, Adelaide, SA 5005, Australia}

\author{Keisho Hidaka}\email{hidaka@u-gakugei.ac.jp}
\affiliation{Department of Physics, Tokyo Gakugei University, Koganei, Tokyo 184-8501, Japan}

\date{\today}

\begin{abstract}
We study the sensitivity of FCC-ee (240~\ensuremath{\text{GeV}}) to the branching ratio of quark flavour violating (QFV) Higgs 
boson decays $H(125) \to bs$ (inclusive of $b\bar{s}$ and $\bar{b}s$). Signal events are $e^- e^+ \to Z H(\to b s)$ 
with four $Z$-boson decay channels $Z \to e^+e^-, \, \mu^+\mu^-, \, \nu\bar\nu, \, q\bar {q}$. 
The MC-generated signal events are selected using physics-motivated selections together with 
channel-dependent BDT classifiers, with jet-flavour identification by using the 
\textsc{ParticleNet} jet-tagging algorithm in order to enhance the signal to background ratio efficiently. 
For the expected total integrated luminosity of $10.8$~$\rm{ab}^{-1}$, the expected $95\%$ CL upper limit on the 
branching ratio $\mathcal{B}(H \to b s)$ is $1.02\,(1.13) \times 10^{-4}$ from the $Z(\nu\bar{\nu})H(bs)$ channel analysis
alone and $5.3\,(5.8) \times 10^{-5}$ from all four channels combined, assuming $0\%$ ($\pm10\%$)
overall normalisation uncertainty of signal and background cross sections using the fast detector 
simulation framework \textsc{Delphes} with the IDEA detector concept, demonstrating that FCC-ee has very high 
sensitivity to this QFV decay mode. Moreover, we find that this branching ratio measurement is very powerful in testing 
and distinguishing models such as the SM, the MSSM with MFV, and the MSSM with general QFV.
\end{abstract}

\maketitle

\section{Introduction}\label{sec:intro}

The discovery of the Higgs boson in 2012 by the ATLAS and CMS collaborations at CERN completed the particle 
content of the Standard Model~\cite{ATLAS:2012yve,CMS:2012qbp}. Since its discovery, subsequent analyses have 
focused on measurements of its properties. In the Standard Model (SM), the Higgs boson decays are not expected 
to exhibit flavour violation at tree-level and the Quark Flavour Violating (QFV) decay branching ratio 
$\mathcal{B}(H \to b s)$ (inclusive of $b\bar{s}$ and $\bar{b}s$) is very small ($\mathcal{B}(H \to b s) \lsim 10^{-7}$) 
even at loop level~\cite{Bejar:2004rz, Kamenik:2023hvi}. In contrast, the Minimal Supersymmetric Standard Model (MSSM) 
with general QFV predicts a sizeable $\mathcal{B}(h^0 \to b s)$~\cite{Bejar:2004rz, Curiel:2002pf, Demir:2003bv, 
Curiel:2003uk, Barenboim:2015fya, Gomez:2015duj, Eberl:2025pjk}, whereas the MSSM with minimal flavour violation (MFV) 
predicts a vanishingly small branching ratio $\mathcal{B}(h^0 \to b s)$~\cite{Eberl:2025pjk}. Here, $h^0$ denotes 
the lighter CP-even neutral Higgs boson in the MSSM, which is identified as the discovered Higgs boson with a mass 
of 125 GeV. Other BSM models such as the Two Higgs Doublet Model~\cite{Branco:2011iw} also predict QFV Higgs boson 
decays~\cite{Kamenik:2023hvi, Herrero-Garcia:2019mcy, Botella:2015hoa, Crivellin:2013wna}.

The Future Circular Collider (FCC) is a proposed collider facility at CERN~\cite{FCC:2025lpp,FCC:2025jtd,FCC:2025uan}. 
During its first phase, it is planned to operate as an electron–positron collider at centre-of-mass energies between 
$\sqrt{s}=90-365$~\gev. The $\sqrt{s} = 240$~\gev run is central to this study, as it is expected to deliver a total 
integrated luminosity of $10.8$~\ab at four interaction points~\cite{FCC:2025lpp}, yielding approximately $2\times10^6$
$e^+e^-\to ZH$ events.

Recent studies of the $H \to bs$ decay have been carried out in the context of the FCC-ee and 
CEPC~\cite{Kamenik:2023hvi, Ruan:2023ksc, Arroyo-Urena:2025mju, selvaggi_2025_7xjde}. 
Ref.~\cite{Ruan:2023ksc} presented an expected upper bound $\mathcal{B}(H \to b s) < 2.2 \times 10^{-4}$ 
(95\% CL) at CEPC and a previous FCC-ee study~\cite{selvaggi_2025_7xjde}, targeting the \nunubs 
final state with an integrated luminosity of 10.8~\ab, reported an upper limit 
$\mathcal{B}(H \to b s) < 3.1 \times 10^{-4}$ (95\% CL), while Ref.~\cite{Arroyo-Urena:2025mju} 
studied the prospects for this decay in the Two Higgs Doublet Model of type III at CEPC and FCC-ee. 
Ref.~\cite{Eberl:2025pjk} presents the prospects for this search at the ILC. 

In this paper, we investigate the sensitivity of the FCC-ee to the $H \to bs$ decay at $\sqrt{s}=240$~\gev. 
We generate signal event sample using a model which extends the SM by adding an effective $H$-$b$-$s$ 
interaction with an effective coupling $Y_{bs}$. We combine four $Z$-boson decay channels $Z \to e^+e^-, 
\, \mu^+\mu^-, \, \nu\bar\nu, \, q\bar {q}$ to maximise the sensitivity. Here we do not study the \tautaubs 
channel explicitly, instead \tautaubs events (followed by hadronic $\tau$ decays) passing the selection criteria 
for \qqbs are included in the \qqbs channel. In addition to 
physics-motivated selection criteria, we employ channel-dependent multivariate classifiers to improve 
signal-to-background discrimination. Jet-flavour identification is performed using the \textsc{ParticleNet} 
jet-tagging algorithm~\cite{Bedeschi:2022rnj}. The statistical analysis is carried out with the 
\textsc{CMS Combine} software~\cite{CMS:2024onh}.

The organisation of this paper is as follows. \autoref{sec:mcsample} describes the Monte Carlo signal 
and background samples and the detector simulation. \autoref{sec:analysis} presents the analysis strategy 
for each of the four channels, including the preselection and further selection criteria, BDT training, and  cutflows. The results, comprising expected upper limits and measurement uncertainties on $\mathcal{B}(H \to bs)$, are presented in \autoref{sec:results}. Conclusions are given in \autoref{sec:conclusions}.

\section{Monte Carlo Event Simulation}\label{sec:mcsample}

The signal process in this analysis, $e^+e^-\to ZH$ with $H\to bs$, is simulated using the SM 
extended by adding an effective $H$-$b$-$s$ interaction to the SM Lagrangian after the symmetry 
breaking: $\mathcal{L} = \mathcal{L}_{SM} + Y_{bs}H(\bar{b}s + \bar{s}b)$. The model includes 
an effective QFV Yukawa coupling $Y_{bs}$ as a free parameter. The Universal \textsc{FeynRules} Output (UFO) 
file for the model~\cite{Darme:2023jdn} is prepared using \fr~\cite{Christensen:2008py} 
and is interfaced to \mg~\cite{Alwall:2014hca}.\footnote{The UFO file for the model is available from
\url{https://github.com/amanmdesai/SM_FCNC_HBS_Model}.}
The signal processes considered in this analysis are listed in \autoref{tab:stage1_signal},
together with the expected number of signal events for an integrated luminosity of $10.8$~\ab,
assuming $\mathcal{B}(H\to bs)=0.1\%$. Additionally, signal MC event samples were also 
generated for $\mathcal{B}(H\to bs)=$ 0.05\%, 0.15\%, 0.30\% and 1.0\%. 
We set the strange quark $\overline{\mathrm{MS}}$ mass as $\bar{m_s} (2\text{ GeV})= 93.5$~MeV~\cite{Bagnaschi:2025lyh,ParticleDataGroup:2024cfk}. The values of $Y_{bs}$ corresponding to 
the various values of $\mathcal{B}(H \to bs)$ are given in \autoref{tab:Ybs_values}. 
The desired $\mathcal{B}(H \to bs)$ value can be obtained by varying the $Y_{bs}$ appropriately. 

These signal processes were simulated at Leading Order (LO) in the SM using
\mg~\cite{Alwall:2014hca}, which handles the hard-scattering matrix element.  
\pythiaN~\cite{Sjostrand:2014zea} was used to simulate parton showering and hadronisation including  
ISR/FSR effects. The cross sections are computed at LO in the SM for all signal
and background processes in our work.

In the rest of the analysis, we consider the case with $\mathcal{B}(H\to bs)=0.1\%$, unless specified otherwise.

\begin{table}[htbp]
\centering
\renewcommand{\arraystretch}{1.1}
\small
\caption{Expected number of signal events, $N_{\text{expected}}$, for all $e^+e^-\to ZH(bs)$
        channels for an expected integrated luminosity of $10.8$~\ab, assuming
        $\mathcal{B}(H\to bs)=0.1\%$. Here $q\bar{q}$ = $u\bar{u}$ + $d\bar{d}$. 
        $Z(X\bar{X})$ and $H(bs)$ presents $Z(\to X\bar{X})$ and $H(\to bs)$, respectively.}
\label{tab:stage1_signal}
\begin{tabular*}{0.6\textwidth}{@{\extracolsep{\fill}} l c}
\toprule
\textbf{Process} & \textbf{$N_{\text{expected}}$} \\
\midrule
$e^+ e^- \to Z(e^+e^-) H(bs)$ & $80$ \\
$e^+ e^- \to Z(\mu^+\mu^-) H(bs)$ & $80$ \\
$e^+ e^- \to Z(\nu\bar{\nu}) H(bs)$ & $479$ \\
$e^+ e^- \to Z(\tau^+\tau^-) H(bs)$ & $80$ \\
$e^+ e^- \to Z(b\bar{b}) H(bs)$ & $349$ \\
$e^+ e^- \to Z(c\bar{c}) H(bs)$ & $273$ \\
$e^+ e^- \to Z(s\bar{s}) H(bs)$ & $353$ \\
$e^+ e^- \to Z(q\bar{q}) H(bs)$ & $626$ \\
\bottomrule
\end{tabular*}
\end{table}

\begin{table}[htbp]
\centering
\small
\renewcommand{\arraystretch}{1.2}
\caption{Values of $Y_{bs}$ corresponding to various values of $\mathcal{B}(H \to bs)$.}
\label{tab:Ybs_values}

\begin{tabular}{c c}
\hline
$\mathcal{B}(H \to bs)$ & $Y_{bs}$ \\
\hline
0.05\% & $3.3 \times 10^{-4}$ \\
0.10\% & $4.7 \times 10^{-4}$ \\
0.15\% & $5.7 \times 10^{-4}$ \\
0.30\% & $8.1 \times 10^{-4}$ \\
1.00\% & $1.5 \times 10^{-3}$ \\
\hline
\end{tabular}
\end{table}

The background processes considered in this study are summarised in \autoref{tab:stage1_backgrounds}. 
The $ZZ$, $WW$, and $q \bar q$ samples were generated using \pythiaN~\cite{Sjostrand:2014zea} alone. 
All remaining background processes were simulated using \whizard~\cite{Kilian:2007gr}, which handles 
the hard-scattering matrix element and beam effects. \pythia~\cite{Sjostrand:2006za} was 
interfaced to \whizard to simulate particle decays, parton showering and hadronisation. 
The effects of ISR of photons and FSR of gluons and photons are incorporated 
in the background processes.

For the \nunubs and \qqbs channels, additional beam-induced backgrounds (ISR-induced backgrounds)
from two-photon and single-photon processes, $\gamma\gamma \to q\bar{q}$,
$\gamma\gamma \to \tau^+\tau^-$, $e^+\gamma \to e^+Z(q\bar{q})$, and
$\gamma e^- \to e^-Z(q\bar{q})$, were also incorporated since these processes can mimic 
the missing-momentum signature of the signal channel.

\begin{table}[htbp]
\centering
\renewcommand{\arraystretch}{1.1}
\small
\caption{Expected number of background events, $N_{\text{expected}}$, for 
        the expected integrated luminosity of $10.8$~\ab, computed from 
        the background process cross sections~\cite{FCC_EE_IDEA_Winter2023}. 
        The last column lists the signal channel for which the process in the 
        first column is used as background. $Z(X\bar{X})$ and $H(X\bar{X})$ 
        presents $Z(\to X\bar{X})$ and $H(\to X\bar{X})$, respectively.}
\label{tab:stage1_backgrounds}
\begin{tabular*}{\textwidth}{@{\extracolsep{\fill}} l c l}
\toprule
\textbf{Background Process} & $N_{\text{expected}}$ & \textbf{Signal Channel} \\
\midrule
$e^+ e^- \to ZZ$                     & $1.47 \times 10^{7}$ &  All channels \\
$e^+ e^- \to W^+ W^-$                & $1.78 \times 10^{8}$ &  All channels  \\
$e^+ e^- \to q\bar{q}$ & $5.69 \times 10^{8}$ &  All channels  \\
$e^+ e^- \to \tau^+\tau^-$ & $5.04 \times 10^{7}$ & All channels \\
\midrule
$\gamma\gamma \to q\bar{q}$          & $2.64 \times 10^{7}$ & \nunubs, \qqbs \\
$\gamma\gamma \to \tau^+\tau^-$      & $9.03 \times 10^{6}$ & \nunubs, \qqbs \\
$e^+\gamma \to e^+ Z(q\bar{q})$   & $2.26 \times 10^{7}$ & \nunubs, \qqbs \\
$\gamma e^- \to e^- Z(q\bar{q})$  & $2.26 \times 10^{7}$ & \nunubs, \qqbs \\
$e^+ e^- \to Z(\nu\bar{\nu}) H(b\bar{b})$ & $2.91 \times 10^{5}$ & \nunubs \\
$e^+ e^- \to Z(\nu\bar{\nu}) H(c\bar{c})$ & $1.44 \times 10^{4}$ & \nunubs \\
$e^+ e^- \to Z(\nu\bar{\nu}) H(s\bar{s})$ & $120$ & \nunubs \\
$e^+ e^- \to Z(\nu\bar{\nu}) H(ZZ)$      & $1.32 \times 10^{4}$ & \nunubs \\
$e^+ e^- \to Z(\nu\bar{\nu}) H(W^+W^-)$  & $1.07 \times 10^{5}$ & \nunubs \\
$e^+ e^- \to Z(\nu\bar{\nu}) H(gg)$      & $4.08 \times 10^{4}$ & \nunubs \\
$e^+ e^- \to Z(\nu\bar{\nu}) H(\tau^+\tau^-)$ & $3.13 \times 10^{4}$ & \nunubs \\
\midrule
$e^+ e^- \to Z(e^+e^-) H(b\bar{b})$  & $4.50 \times 10^{4}$ & \eebs \\
$e^+ e^- \to Z(e^+e^-) H(c\bar{c})$  & $2.24 \times 10^{3}$ & \eebs \\
$e^+ e^- \to Z(e^+e^-) H(s\bar{s})$  & $18.6$ & \eebs \\
$e^+ e^- \to Z(e^+e^-) H(ZZ)$        & $2.04 \times 10^{3}$ & \eebs \\
$e^+ e^- \to Z(e^+e^-) H(W^+W^-)$   & $1.66 \times 10^{4}$ & \eebs \\
$e^+ e^- \to Z(e^+e^-) H(gg)$        & $6.33 \times 10^{3}$ & \eebs \\
$e^+ e^- \to Z(e^+e^-) H(\tau^+\tau^-)$ & $4.85 \times 10^{3}$ & \eebs \\
\midrule
$e^+ e^- \to Z(\mu^+\mu^-) H(b\bar{b})$ & $4.26 \times 10^{4}$ & \mumubs \\
$e^+ e^- \to Z(\mu^+\mu^-) H(c\bar{c})$ & $2.11 \times 10^{3}$ & \mumubs \\
$e^+ e^- \to Z(\mu^+\mu^-) H(s\bar{s})$ & $17.5$ & \mumubs \\
$e^+ e^- \to Z(\mu^+\mu^-) H(ZZ)$      & $1.93 \times 10^{3}$ & \mumubs \\
$e^+ e^- \to Z(\mu^+\mu^-) H(W^+W^-)$  & $1.57 \times 10^{4}$ & \mumubs \\
$e^+ e^- \to Z(\mu^+\mu^-) H(gg)$      & $5.98 \times 10^{3}$ & \mumubs \\
$e^+ e^- \to Z(\mu^+\mu^-) H(\tau^+\tau^-)$ & $4.58 \times 10^{3}$ & \mumubs \\
\bottomrule
\end{tabular*}
\end{table}

\begin{table}[htbp]
\ContinuedFloat
\centering
\renewcommand{\arraystretch}{1.1}
\small
\caption{(continued) Expected number of background events, $N_{\text{expected}}$, for 
        the expected integrated luminosity of $10.8$~\ab, computed from 
        the background process cross sections~\cite{FCC_EE_IDEA_Winter2023}. 
        The last column lists the signal channel for which the process in the 
        first column is used as background. $Z(X\bar{X})$ and $H(X\bar{X})$ 
        presents $Z(\to X\bar{X})$ and $H(\to X\bar{X})$, respectively. In ``Background Process'' 
        $e^+ e^- \to Z(q \bar{q}) H(X\bar{X})$, $q \bar{q}$ presents $u\bar{u} + d\bar{d}$.}
\begin{tabular*}{\textwidth}{@{\extracolsep{\fill}} l c l}
\toprule
\textbf{Background Process} & $N_{\text{expected}}$ & \textbf{Signal Channel} \\
\midrule
$e^+ e^- \to Z(b\bar{b}) H(b\bar{b})$ & $1.88 \times 10^{5}$ & \qqbs \\
$e^+ e^- \to Z(b\bar{b}) H(c\bar{c})$ & $9.36 \times 10^{3}$ & \qqbs \\
$e^+ e^- \to Z(b\bar{b}) H(s\bar{s})$ & $77.7$ & \qqbs \\
$e^+ e^- \to Z(b\bar{b}) H(ZZ)$      & $8.55 \times 10^{3}$ & \qqbs \\
$e^+ e^- \to Z(b\bar{b}) H(W^+W^-)$  & $6.97 \times 10^{4}$ & \qqbs \\
$e^+ e^- \to Z(b\bar{b}) H(gg)$     & $2.65 \times 10^{4}$ & \qqbs \\
$e^+ e^- \to Z(b\bar{b}) H(\tau^+\tau^-)$ & $2.03 \times 10^{4}$ & \qqbs \\
\midrule
$e^+ e^- \to Z(c\bar{c}) H(b\bar{b})$ & $1.47 \times 10^{5}$ & \qqbs \\
$e^+ e^- \to Z(c\bar{c}) H(c\bar{c})$ & $7.29 \times 10^{3}$ & \qqbs \\
$e^+ e^- \to Z(c\bar{c}) H(s\bar{s})$ & $60.6$ & \qqbs \\
$e^+ e^- \to Z(c\bar{c}) H(ZZ)$     & $6.66 \times 10^{3}$ & \qqbs \\
$e^+ e^- \to Z(c\bar{c}) H(W^+W^-)$  & $5.42 \times 10^{4}$ & \qqbs \\
$e^+ e^- \to Z(c\bar{c}) H(gg)$      & $2.06 \times 10^{4}$ & \qqbs \\
$e^+ e^- \to Z(c\bar{c}) H(\tau^+\tau^-)$ & $1.58 \times 10^{4}$ & \qqbs \\
\midrule
$e^+ e^- \to Z(s\bar{s}) H(b\bar{b})$ & $1.88 \times 10^{5}$ & \qqbs \\
$e^+ e^- \to Z(s\bar{s}) H(c\bar{c})$ & $9.35 \times 10^{3}$ & \qqbs \\
$e^+ e^- \to Z(s\bar{s}) H(s\bar{s})$ & $77.7$ & \qqbs \\
$e^+ e^- \to Z(s\bar{s}) H(ZZ)$      & $8.54 \times 10^{3}$ & \qqbs \\
$e^+ e^- \to Z(s\bar{s}) H(W^+W^-)$  & $6.96 \times 10^{4}$ & \qqbs \\
$e^+ e^- \to Z(s\bar{s}) H(gg)$      & $2.65 \times 10^{4}$ & \qqbs \\
$e^+ e^- \to Z(s\bar{s}) H(\tau^+\tau^-)$ & $2.03 \times 10^{4}$ & \qqbs \\
\midrule
$e^+ e^- \to Z(q\bar{q}) H(b\bar{b})$ & $3.36 \times 10^{5}$ & \qqbs \\
$e^+ e^- \to Z(q\bar{q}) H(c\bar{c})$ & $1.67 \times 10^{4}$ & \qqbs \\
$e^+ e^- \to Z(q\bar{q}) H(s\bar{s})$ & $138$ & \qqbs \\
$e^+ e^- \to Z(q\bar{q}) H(ZZ)$      & $1.52 \times 10^{4}$ & \qqbs \\
$e^+ e^- \to Z(q\bar{q}) H(W^+W^-)$  & $1.24 \times 10^{5}$ & \qqbs \\
$e^+ e^- \to Z(q\bar{q}) H(gg)$      & $4.72 \times 10^{4}$ & \qqbs \\
$e^+ e^- \to Z(q\bar{q}) H(\tau^+\tau^-)$ & $3.61 \times 10^{4}$ & \qqbs \\
\midrule
$e^+ e^- \to Z(\tau^+\tau^-) H(b\bar{b})$ & $4.25 \times 10^{4}$ & \qqbs \\
$e^+ e^- \to Z(\tau^+\tau^-) H(c\bar{c})$ & $2.11 \times 10^{3}$ & \qqbs \\
$e^+ e^- \to Z(\tau^+\tau^-) H(s\bar{s})$ & $17.5$ & \qqbs \\
$e^+ e^- \to Z(\tau^+\tau^-) H(ZZ)$      & $1.93 \times 10^{3}$ & \qqbs \\
$e^+ e^- \to Z(\tau^+\tau^-) H(W^+W^-)$  & $1.57 \times 10^{4}$ & \qqbs \\
$e^+ e^- \to Z(\tau^+\tau^-) H(gg)$      & $5.97 \times 10^{3}$ & \qqbs \\
$e^+ e^- \to Z(\tau^+\tau^-) H(\tau^+\tau^-)$ & $4.57 \times 10^{3}$ & \qqbs \\
\bottomrule
\end{tabular*}
\end{table}

All signal and background event samples generated by MC calculations are 
subsequently passed through the parametric simulation of the IDEA detector~\cite{IDEAStudyGroup:2025gbt} implemented using \textsc{Delphes}~\cite{deFavereau:2013fsa}. 
The simulation chain is executed within the \textsc{Key4hep} framework~\cite{Key4hep:2023nmr}. 
The background samples used in this analysis were produced by the FCC-ee Collaboration 
as a part of their \textsc{Winter2023} campaign~\cite{FCC_EE_IDEA_Winter2023}.
The analysis adopts a right-handed coordinate system centred at the interaction point. 
The $x$-axis points towards the centre of the FCC-ee ring, the $y$-axis is directed upward,
and the $z$-axis lies along the $e^-$ beam direction. The azimuthal angle $\phi$ is 
measured from the $x$-axis and the polar angle $\theta$ from the $z$-axis. The simulation assumes 
that the tracks of electrons and muons with $p_T > 100$~MeV and $|\eta| < 2.56$ are 
reconstructed with 100\% efficiency with $\eta$ being the pseudorapidity. 
After smearing, the identification efficiency for electrons and muons is 99\% for $E>2$~\gev 
and $|\eta| < 3$~\cite{IDEAStudyGroup:2025gbt}. The detector resolutions for the physics objects 
were considered according to Ref.~\cite{FCC_EE_IDEA_Winter2023}.

We use the exclusive Durham $k_T$ algorithm implemented in the \textsc{FastJet} 
package~\cite{Ellis:1993tq,Catani:1991hj,Catani:1993hr,Cacciari:2011ma} to reconstruct jets. 
The distance between two particles labelled $i,j$ is given by~\cite{Cacciari:2011ma}:

\begin{equation}
    d_{ij} = 2\,\mathrm{min}(E_{i}^2,\,E_{j}^2)\,(1-\cos\theta_{ij})
\end{equation}
Here $\theta_{ij}$ is the angle between the momenta of the two particles $i$ and $j$.

We adopt the $E$-recombination scheme, with $N=2$ for final states yielding two jets and $N=4$ 
for four jets final states of the \qqbs channel (and \tautaubs channel with hadronic $\tau$ decays). 
The resulting jets are ordered by decreasing energy ($E_{jet1} > E_{jet2} > ...$).  
In all cases, the electrons and muons with momentum p > 20 GeV are excluded in the jet clustering procedure.

We employ the \textsc{ParticleNet} jet-flavour tagging algorithm~\cite{jet_tagging,Bedeschi:2022rnj}, 
accessed via \textsc{FCCAnalyses}~\cite{francois_2025_kz4kp,helsens_2025_15528870}. 
This algorithm uses the kinematics and identity of jet constituents, together with track 
parameter information. The training input features are summarised in 
Ref.~\cite{jet_tagging,Bedeschi:2022rnj}. As its output, the algorithm assigns to each jet 
a probability of originating from a $b$, $c$, $s$, $u$, or $d$ quark, a gluon, or a $\tau$ lepton. 
The jet-flavour-tag scores are denoted as, for example, $\mathcal{P}_j(b)$, which represents the 
probability that a jet $j$ originates from a $b$ quark.

In the following section, all background event samples are scaled to an integrated
luminosity of $10.8$~\ab, giving the expected number of background events shown
in \autoref{tab:stage1_backgrounds}. Signal event samples are likewise scaled to an
integrated luminosity of $10.8$~\ab, giving the expected number of signal events
shown in \autoref{tab:stage1_signal}, where the underlying signal process cross sections
are normalised to the SM cross section for $e^+e^-\to ZH$, multiplied with
$\mathcal{B}(H\to bs) = 0.1\%$ assumed throughout unless stated otherwise and the
corresponding $Z$ boson decay branching ratios.

\section{Analysis}\label{sec:analysis}

\begin{figure}[htbp]
    \centering
    \includegraphics[width=1.\linewidth]{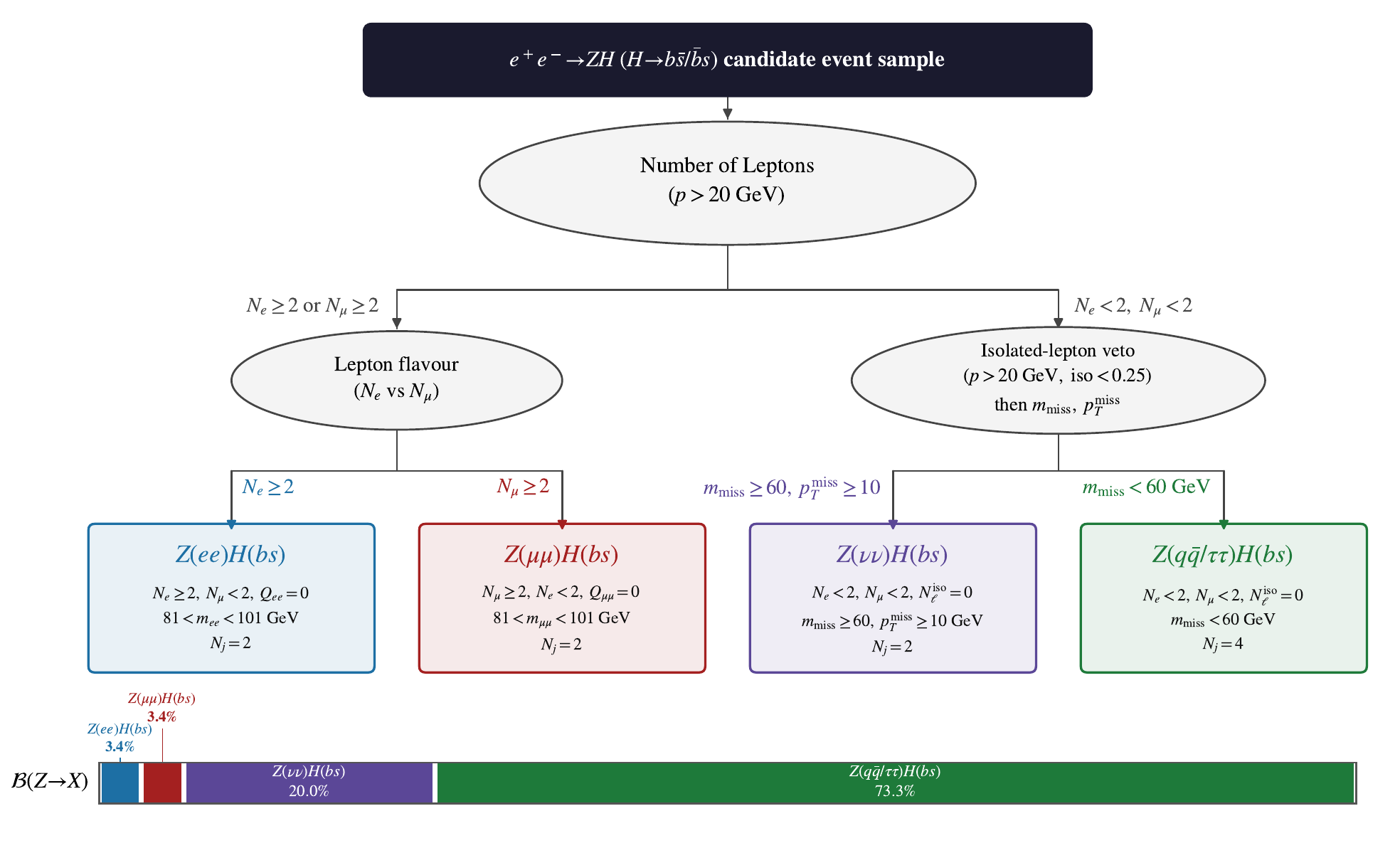}
\caption{A representative diagram for the preselection criteria defining the mutually exclusive 
         analysis channels. Channels are separated by the number of electrons and muons 
         (with $p>20$~\gev), the net electric charge $Q_{\ell\ell}$ and invariant mass 
         $m_{\ell\ell}$ of the Z-boson candidate lepton pair, the isolated-lepton veto, and 
         the missing mass $m_{\text{miss}}$ and missing transverse momentum 
         $p_T^{\text{miss}}$, as defined in the text.}
\label{fig:orthonormal}
\end{figure}

The four analysis channels are defined by the $Z$-boson decay mode: \eebs, \mumubs, \nunubs, 
and \qqbs. Channel orthogonality is enforced through a set of preselection criteria, 
summarised in \autoref{fig:orthonormal}. In particular, events are preselected by the number of
electrons ($N_e$) and muons ($N_\mu$) with momentum $p > 20$~\gev. Events with $N_e \geq 2$ and
$N_\mu < 2$ ($N_\mu \geq 2$ and $N_e < 2$) enter the \eebs channel (\mumubs channel). 
On the other hand, the events with $N_e < 2$ and $N_\mu < 2$ are candidates for the \nunubs and 
\qqbs channels, provided they contain no isolated lepton (with relative cone isolation 
\footnote{Having in mind the possible FSR of a photon from the isolated lepton, 
the relative cone isolation is defined as the ratio of the scalar sum of momenta of 
reconstructed particles within a cone region of $0.01 < \Delta R < 0.5$ around the 
direction of the lepton to the lepton momentum, where the radius $\Delta R$ is defined 
as $\Delta R = \sqrt{(\Delta \eta)^2 + (\Delta \phi) ^2}$ with $\eta$ and $\phi$ being 
the pseudorapidity and azimuthal angle, respectively ~\cite{Li:2025kjy}.}
below 0.25).  
A selection on the missing mass is then applied to distinguish events belonging to 
\nunubs and \qqbs. In particular, \nunubs requires $m_{\text{miss}} \geq 60$~\gev 
and $p_T^{\text{miss}} \geq 10$~\gev, whereas \qqbs requires $m_{\text{miss}} < 60$~\gev. 
We emphasise that for analysis purposes, the \tautaubs events passing the preselection 
criteria for \qqbs were taken as a part of the signal channel \qqbs in our analysis.

\subsection{\eebs and \mumubs Channels}

For the \eebs (\mumubs) signal channel, as preselection to extract the signal events 
from generated events efficiently, the following requirements are imposed: 
(i) there must be at least two electrons (muons) and less than two muons (electrons), all with 
momentum $p > 20$~\gev in the event, (ii) the electron (muon) pair with invariant mass closest to $m_Z$ 
is taken as the $Z$-boson candidate pair and is required to have zero net electric charge, (iii) the 
invariant mass of the $Z$-boson candidate lepton pair is required to be within $(81,\,101)$~\gev, and 
(iv) jets are reconstructed in each event, after excluding the electrons and muons with momentum 
$p > 20$~\gev, using the Durham $k_T$ algorithm~\cite{Ellis:1993tq, Catani:1991hj, Catani:1993hr, Cacciari:2011ma} 
with $N_{\rm jet} = 2$, yielding final states with two oppositely charged same-flavour leptons and 
two jets arising from the Higgs decay.\\
In addition to this preselection, the following requirements are imposed as further selection to 
enhance the signal to background ratio: (i) the combined jet-flavour-tag score $\mathcal{P}(bs)$ 
(defined below) must satisfy $\mathcal{P}(bs) > 0.2$, (ii) requirement on the jet substructure variable, 
$\sqrt{d_{23}} < 50$~\gev ~is imposed to ensure consistency with a two-jet topology, and (iii) finally, 
the reconstructed Higgs recoil mass, $M_{\mathrm{Recoil}}$ (defined below), is required to lie within 
$(115,\,135)$~\gev.

These signal and background events, after the preselection and the further selection, are 
then passed through the Boosted Decision Tree (BDT)~\cite{Coadou:2022nsh} implemented using the \xgboost 
package~\cite{Chen:2016:XGBoost}, configured with the hyperparameters listed in \autoref{tab:xgb_params}. 
In addition to the final-state four-momenta, several physics-motivated derived quantities such as the Higgs 
recoil mass are used as input features (variables) of BDT. 
The Higgs recoil mass variable is defined as:

\begin{equation}
M_{\mathrm{Recoil}}^2 = s + m_{\ell\ell}^2 - 2\,E_{\ell\ell}\,\sqrt{s}
\label{eq:recoil_mass}
\end{equation}

\noindent where $m_{\ell\ell}$ and $E_{\ell\ell}$ denote the invariant mass and energy of the reconstructed 
lepton pair. This recoil mass distribution peaks at $M_H$ for the $Z(\ell\ell)H(bs)$ signal events 
and the corresponding recoil mass selection provides strong rejection of $ZZ$, $WW$, and
$q \bar{q}$, $\tau^+ \tau^-$ (with $\ell^+\ell^-$ induced by ISR effect) background events. 

A key requirement is that jets arising from the hadronisation of $b$ or $s$ quarks are correctly identified. 
We therefore include all seven jet-flavour-tag scores $\mathcal{P}_{j}(x)$ ($x=b,c,s,u,d,g,\tau$) obtained 
from the jet-tagging algorithm as input features (variables) of BDT. 
Moreover, products of these flavour-tag scores are included as additional input features. 
These are defined as follows: 

\begin{equation}
\begin{aligned}
\mathcal{P}(bb) &= \mathcal{P}_{jet1}(b)\,\mathcal{P}_{jet2}(b) \\
\mathcal{P}(cc) &= \mathcal{P}_{jet1}(c)\,\mathcal{P}_{jet2}(c) \\
\mathcal{P}(bs) &= \mathcal{P}_{jet1}(b)\,\mathcal{P}_{jet2}(s) + \mathcal{P}_{jet1}(s)\,\mathcal{P}_{jet2}(b)
\end{aligned}
\end{equation}

Furthermore, we also include physics-motivated variables such as the dijet invariant mass, 
$Z$-boson kinematics, and a momentum-balance variable defined as the ratio of the $p_T$ 
difference to the $p_T$ sum for $p_T$ of jet pair and $p_T$ of lepton pair.

\begin{figure}[htbp]
    \centering

    \begin{subfigure}{0.48\linewidth}
        \centering
        \includegraphics[width=\linewidth]{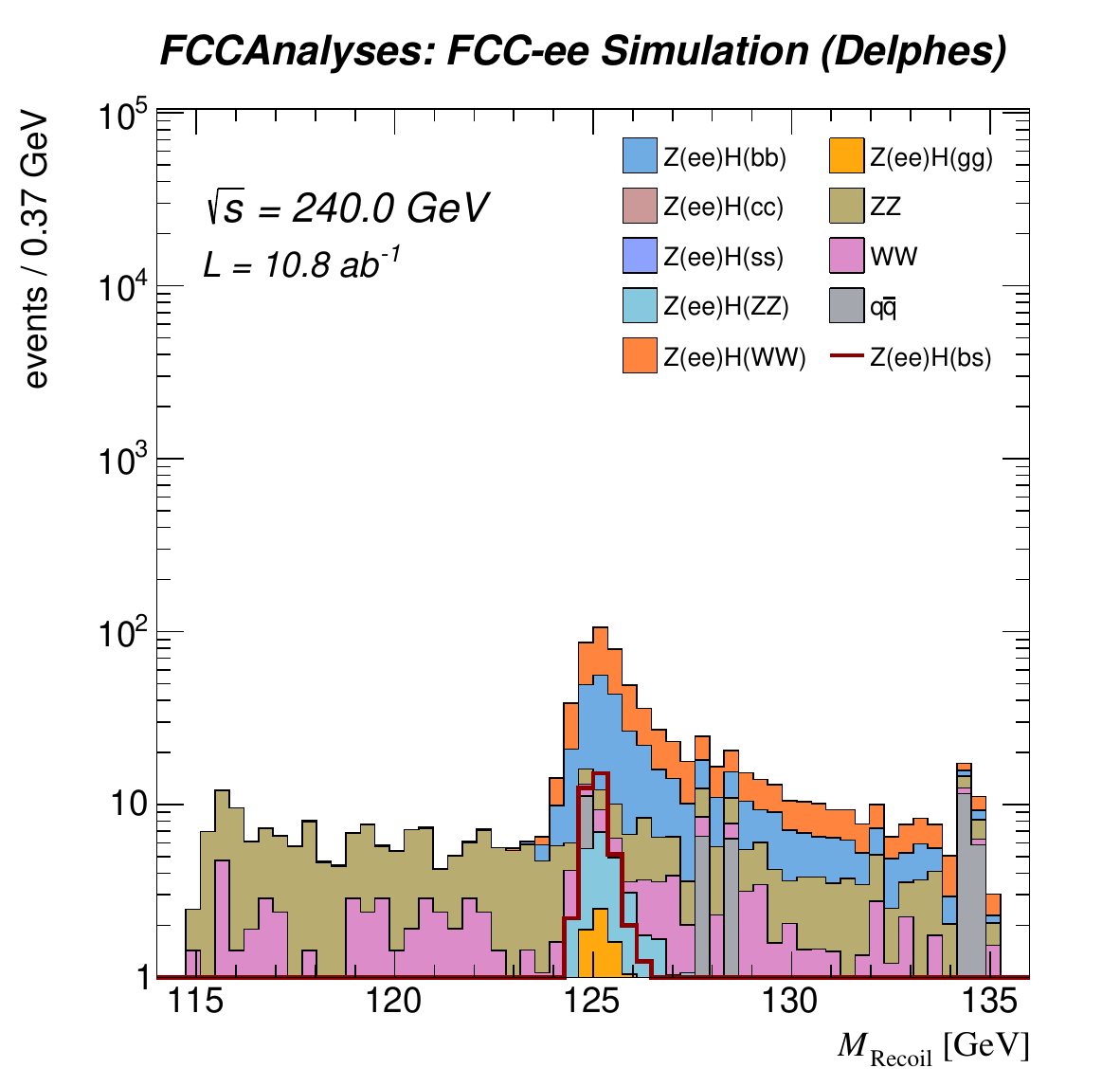}
    \end{subfigure}
    \begin{subfigure}{0.48\linewidth}
        \centering
        \includegraphics[width=\linewidth]{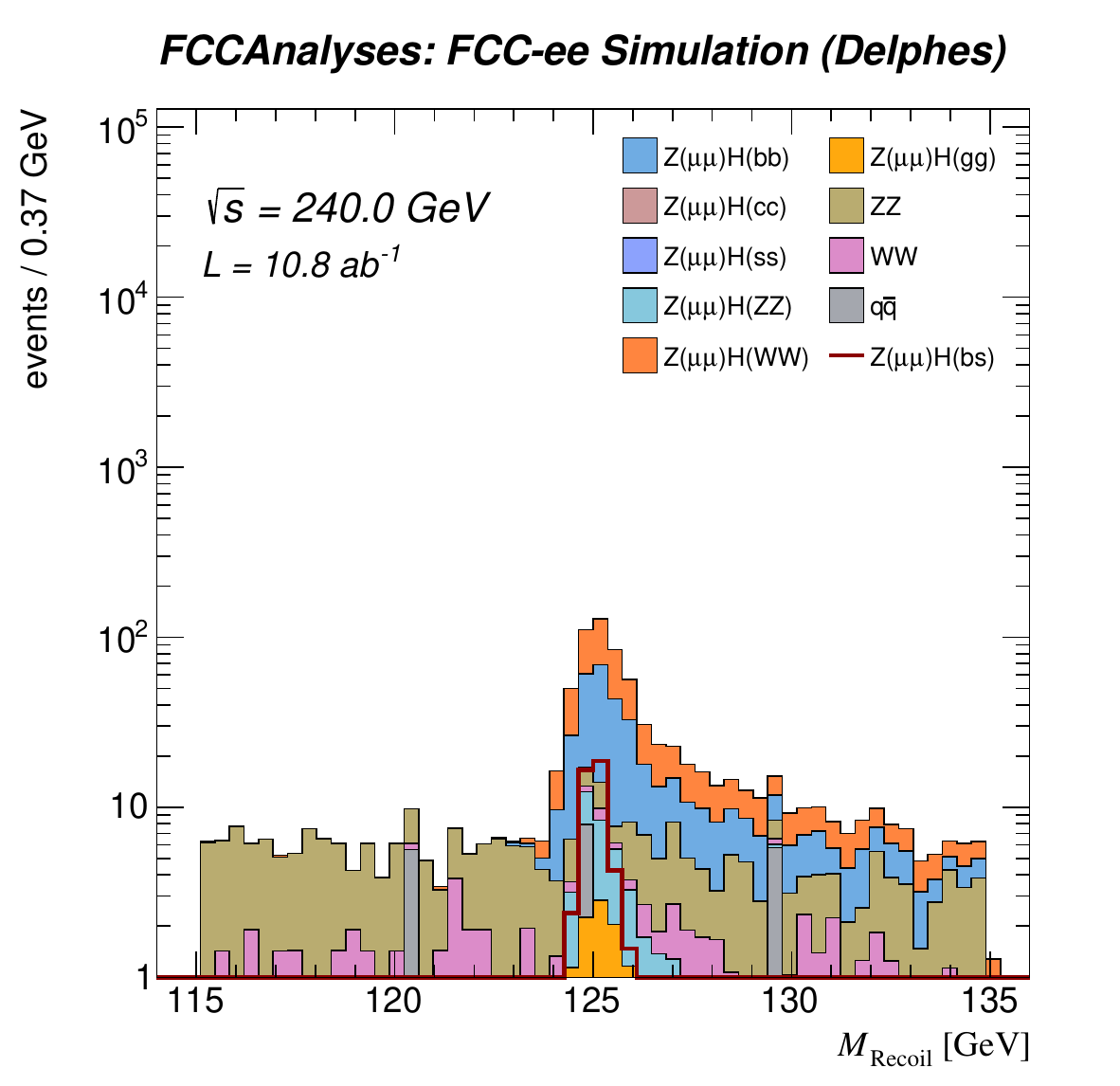}
    \end{subfigure}

    \vspace{0.2cm}

    \begin{subfigure}{0.48\linewidth}
        \centering
        \includegraphics[width=\linewidth]{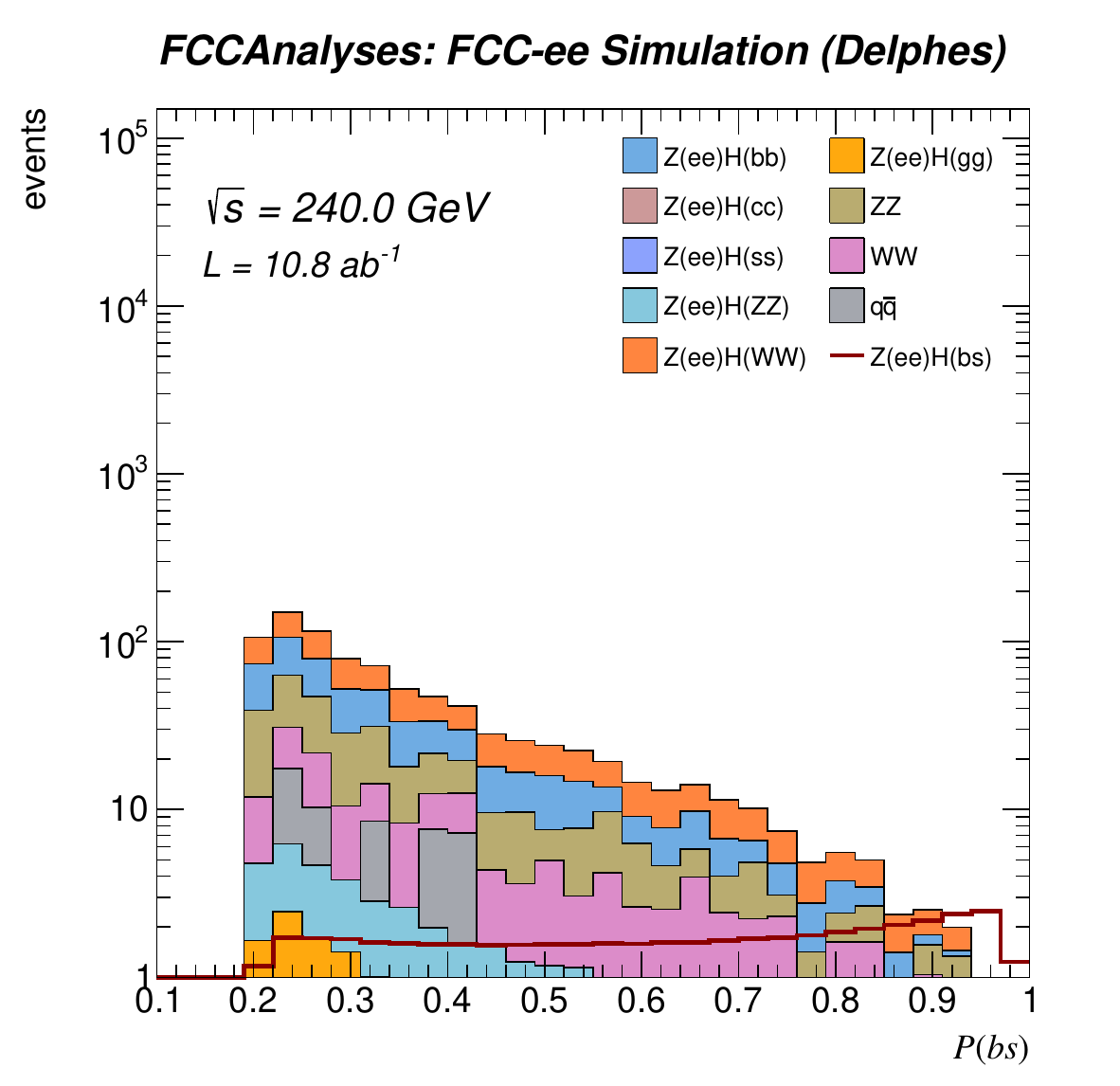}
    \end{subfigure}
    \begin{subfigure}{0.48\linewidth}
        \centering
        \includegraphics[width=\linewidth]{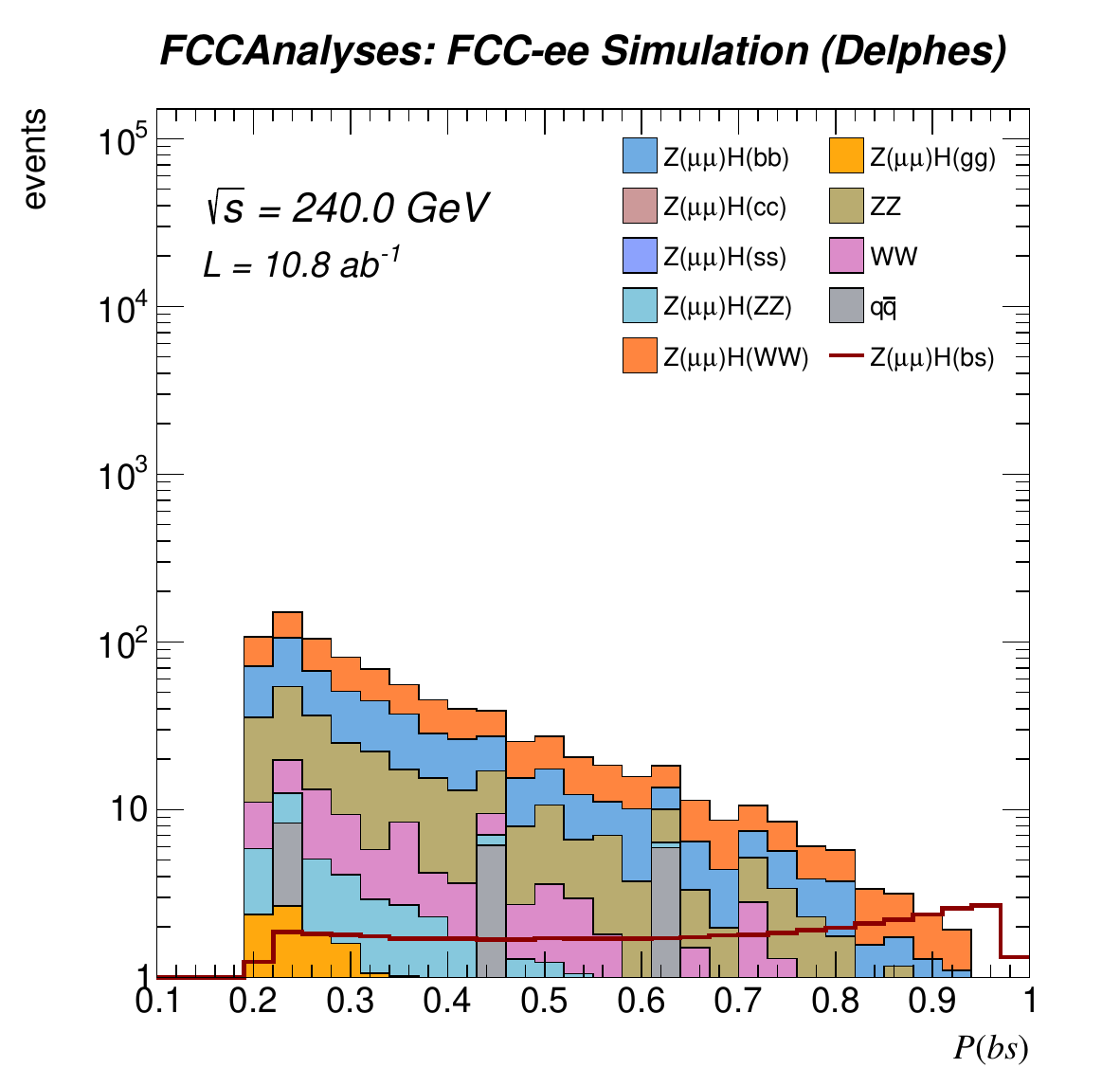}
    \end{subfigure}
    \caption{The Higgs recoil mass $M_{\mathrm{Recoil}}$ (top) and 
     the $\mathcal{P}(bs)$ (bottom) distributions of the signal and background events 
     for the \eebs (left) and \mumubs (right) signal channels after the preselection 
     and the further selection (before applying the BDT-score selection), assuming 
     $\mathcal{B}(H\to bs)=0.1\%$. All of the backgrounds not shown in this 
     figure are excluded by the preselection and the further selection.}
    \label{fig:plots_llqq}
\end{figure}

The distributions of the Higgs recoil mass $M_{Recoil}$ and the $\mathcal{P}(bs)$ score 
for the \eebs and \mumubs channels are shown in \autoref{fig:plots_llqq}. The signal exhibits a 
nearly flat $\mathcal{P}(bs)$ distribution with a slight enhancement towards unity, whereas 
the backgrounds fall steeply from the $\mathcal{P}(bs) > 0.2$ selection threshold towards unity.

\begin{table}[hbp]
\raggedright
\footnotesize
\caption{Hyperparameters used for the \textsc{XGBoost} classifier training (BDT training).}
\label{tab:xgb_params}
\begin{tabular}{lll}
\hline
\textbf{Parameter} & \textbf{Value} & \textbf{Description} \\
\hline
Objective & \texttt{binary:logistic} & Binary classification \\
Evaluation metric & \texttt{logloss} & Cross-entropy loss \\
Maximum tree depth & 4 & Maximum tree depth \\
Subsample fraction & 0.6 & Fraction of events sampled per iteration \\
Column sample fraction & 0.6 & Fraction of features sampled per tree \\
Number of estimators & 1500 & Maximum number of trees \\
Early stopping rounds & 50 & Stop after 50 rounds without improvement \\
Learning rate & 0.08 & Boosting step size \\
$L_1$ regularisation ($\alpha$) & 1 & L1 penalty on leaf weights \\
$L_2$ regularisation ($\lambda$) & 10 & L2 penalty on leaf weights \\
Gamma & 3 & Minimum loss reduction for splitting \\
Minimum child weight & 50 & Minimum weight in child nodes \\
Maximum delta step & 0 & Maximum step per tree weight update (0: no constraint) \\
Tree construction method & \texttt{hist} & Histogram-based tree construction \\
\hline
\end{tabular}
\end{table}

\begin{figure}[htbp]
    \centering
    \includegraphics[width=0.8\linewidth]{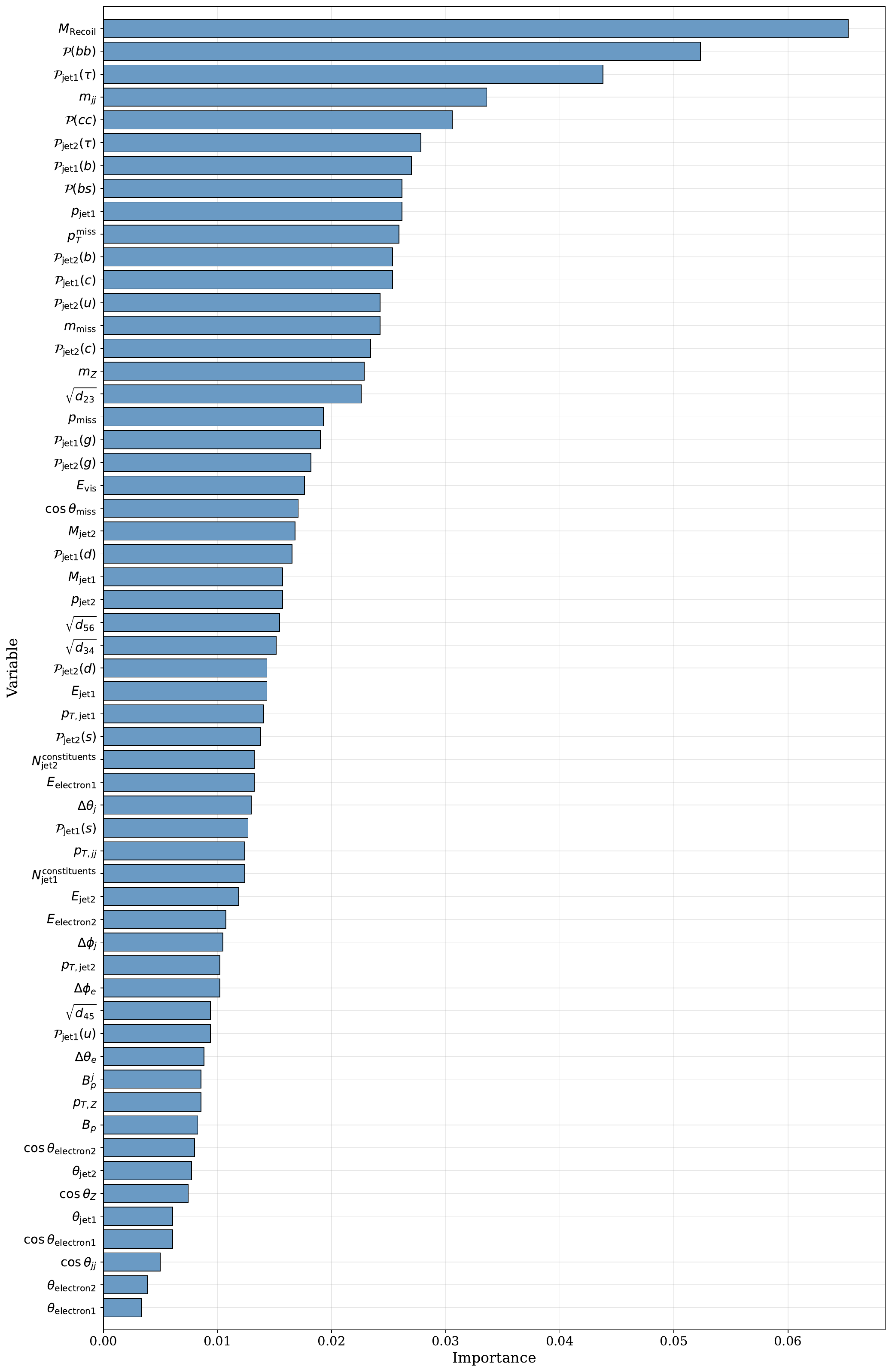}
    \caption{BDT input variable importances for the signal channel \eebs obtained in the training with the hyperparameter setting of \autoref{tab:xgb_params}.
             The figure shows the importance of each input variable as evaluated by the BDT.}
    \label{fig:importance_eeqq}
\end{figure}

\begin{figure}[htbp]
    \centering
    \includegraphics[width=0.8\linewidth]{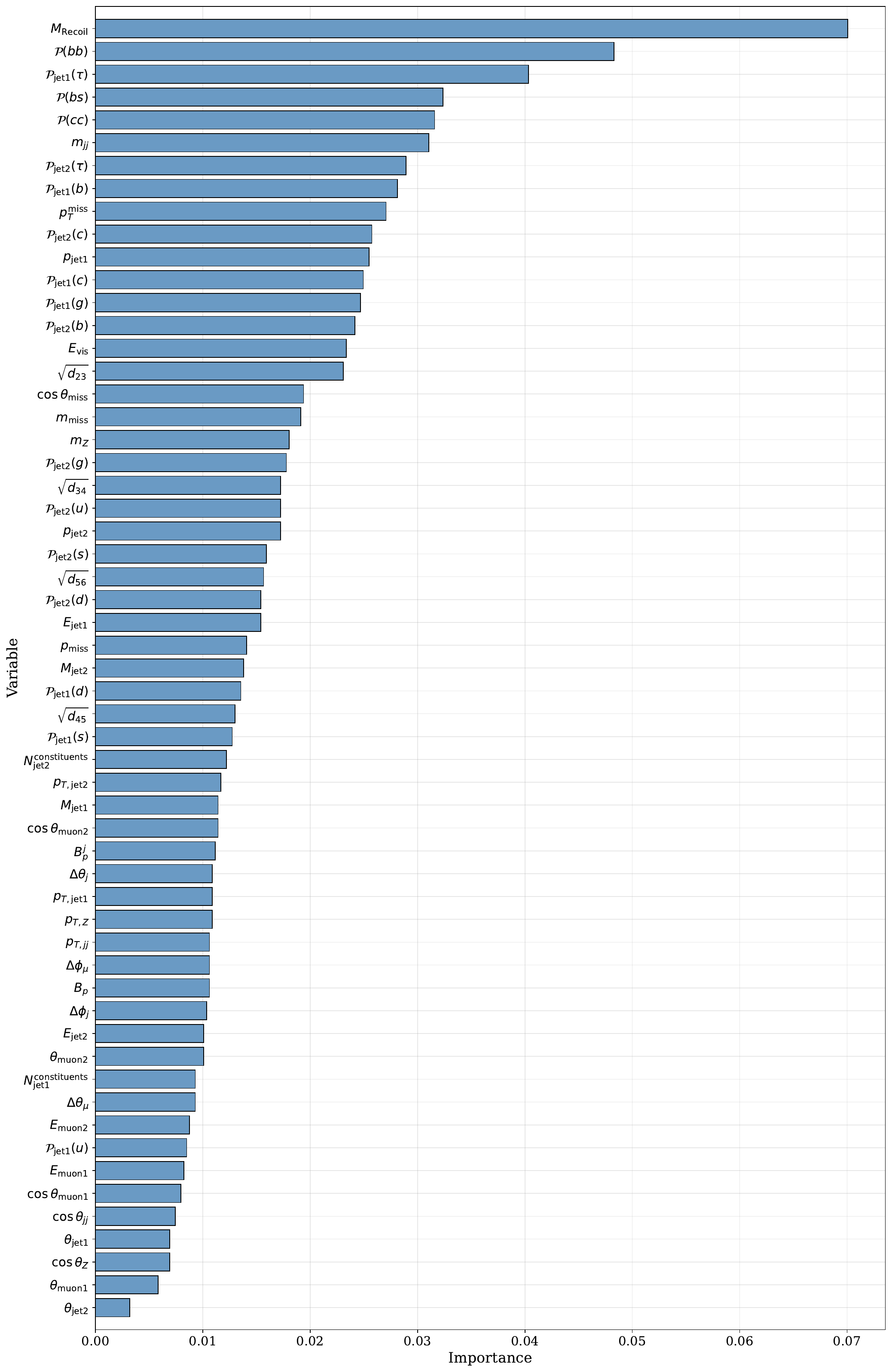}
    \caption{BDT input variable importances for the signal channel \mumubs obtained in the training with the hyperparameter setting of \autoref{tab:xgb_params}.
             The figure shows the importance of each input variable as evaluated by the BDT.}
    \label{fig:importance_mumuqq}
\end{figure}

The BDT input variables for the signal channel \eebs are listed in \autoref{tab:ml_vars_eeqq}; 
an equivalent variable set, with electron labels replaced by muon labels, is used for the \mumubs channel. 
The $\theta_{\text{miss}}$, $\theta_{jj}$ is the angle between the missing momentum, dijet momentum 
and the beam $e^-$ momentum, respectively.
The optimal input variable importances for the \eebs and \mumubs channels are shown in \autoref{fig:importance_eeqq}
and \autoref{fig:importance_mumuqq}, respectively. The Higgs recoil mass $M_{\mathrm{Recoil}}$,
$\mathcal{P}(bb)$, $\mathcal{P}(bs)$, $\mathcal{P}(cc)$, the dijet mass $m_{jj}$, and the individual jet-flavour-tag scores
$\mathcal{P}_{\mathrm{jet1}}, \mathcal{P}_{\mathrm{jet2}}$ are among the most discriminating variables.

\begin{table}[htbp]
\raggedright
\footnotesize

\renewcommand{\arraystretch}{1.25}
\caption{The BDT input variables for the signal channel \eebs. ``$Z$'' presents 
          $e^+ e^-$ for the Group ``$Z$ boson \& recoil mass'', e.g. $m_Z=m_{e^+ e^-}$.}
\label{tab:ml_vars_eeqq}
\begin{tabular}{l l}
\toprule
\textbf{Group} & \textbf{Variables} \\
\midrule
Missing-momentum system
  & $p_{\text{miss}},\ p_T^{\text{miss}},\ m_{\text{miss}},\ \cos\theta_{\text{miss}},\ E_{\text{vis}}$ \\
$Z$ boson \& recoil mass
  & $m_Z,\ E_Z,\ p_{T,Z},\ \cos\theta_Z,\ M_{\mathrm{Recoil}}$ \\
First electron
  & $E_{\mathrm{electron1}},\ \cos\theta_{\mathrm{electron1}},\ \theta_{\mathrm{electron1}}$ \\
Second electron
  & $E_{\mathrm{electron2}},\ \cos\theta_{\mathrm{electron2}},\ \theta_{\mathrm{electron2}}$ \\
Lepton event topology
  & $B_p$\footnote{This variable represents the difference of the individual lepton transverse momenta divided by their sum; 
    the same variable $B_p^j$ is defined for jet as well.}$,\ \Delta\theta_e,\ \Delta\phi_e$ \\
Jet\,1 kinematics
  & $E_{\mathrm{jet1}},\ p_{\mathrm{jet1}},\ \theta_{\mathrm{jet1}},\
    p_{T,\mathrm{jet1}},\ M_{\mathrm{jet1}},\ N_{\mathrm{jet1}}^{\mathrm{constituents}}$ \\
Jet\,2 kinematics
  & $E_{\mathrm{jet2}},\ p_{\mathrm{jet2}},\ \theta_{\mathrm{jet2}},\
    p_{T,\mathrm{jet2}},\ M_{\mathrm{jet2}},\ N_{\mathrm{jet2}}^{\mathrm{constituents}}$ \\
Dijet topology
  & $B_p^j,\ \Delta\theta_j,\ \Delta\phi_j$ \\
Dijet kinematics
  & $m_{jj},\ p_{T,jj},\ \cos\theta_{jj}$ \\
Jet\,1 flavour-tag scores
  & $\mathcal{P}_{\mathrm{jet1}}(b),\ \mathcal{P}_{\mathrm{jet1}}(c),\ \mathcal{P}_{\mathrm{jet1}}(s),\
  \mathcal{P}_{\mathrm{jet1}}(u),\ \mathcal{P}_{\mathrm{jet1}}(d),\ \mathcal{P}_{\mathrm{jet1}}(g),\ 
  \mathcal{P}_{\mathrm{jet1}}(\tau)$ \\
Jet\,2 flavour-tag scores
  & $\mathcal{P}_{\mathrm{jet2}}(b),\ \mathcal{P}_{\mathrm{jet2}}(c),\ \mathcal{P}_{\mathrm{jet2}}(s),\
  \mathcal{P}_{\mathrm{jet2}}(u),\ \mathcal{P}_{\mathrm{jet2}}(d),\ \mathcal{P}_{\mathrm{jet2}}(g),\ 
  \mathcal{P}_{\mathrm{jet2}}(\tau)$ \\
Multi-jet flavour-tag scores
  & $\mathcal{P}(bs),\ \mathcal{P}(bb),\ \mathcal{P}(cc)$ \\
Durham jet-clustering scales
  & $\sqrt{d_{23}},\ \sqrt{d_{34}},\ \sqrt{d_{45}},\ \sqrt{d_{56}}$ \\
\bottomrule
\end{tabular}
\end{table}

\begin{figure}
    \centering
    \includegraphics[width=0.48\linewidth]{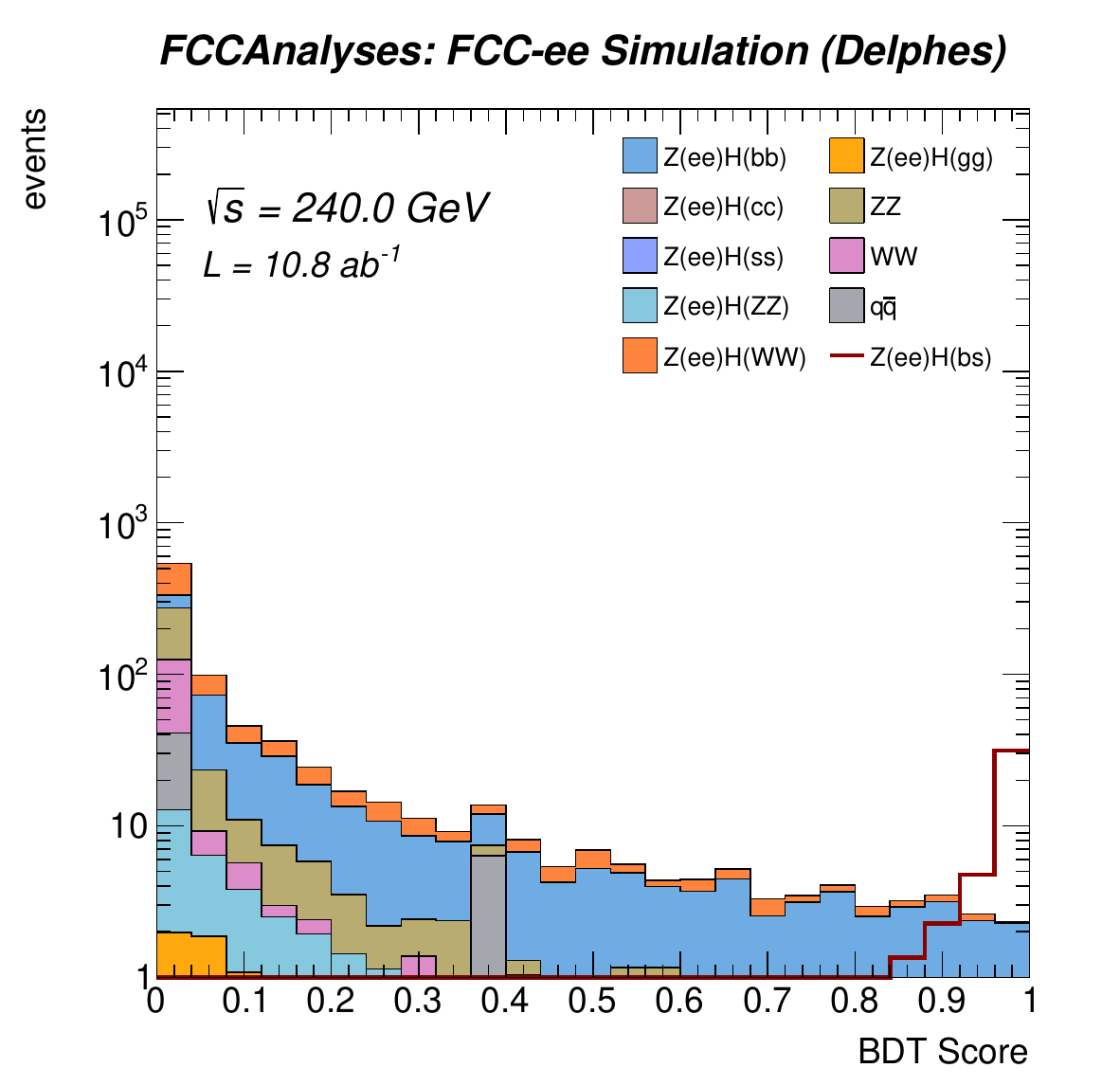}
    \includegraphics[width=0.48\linewidth]{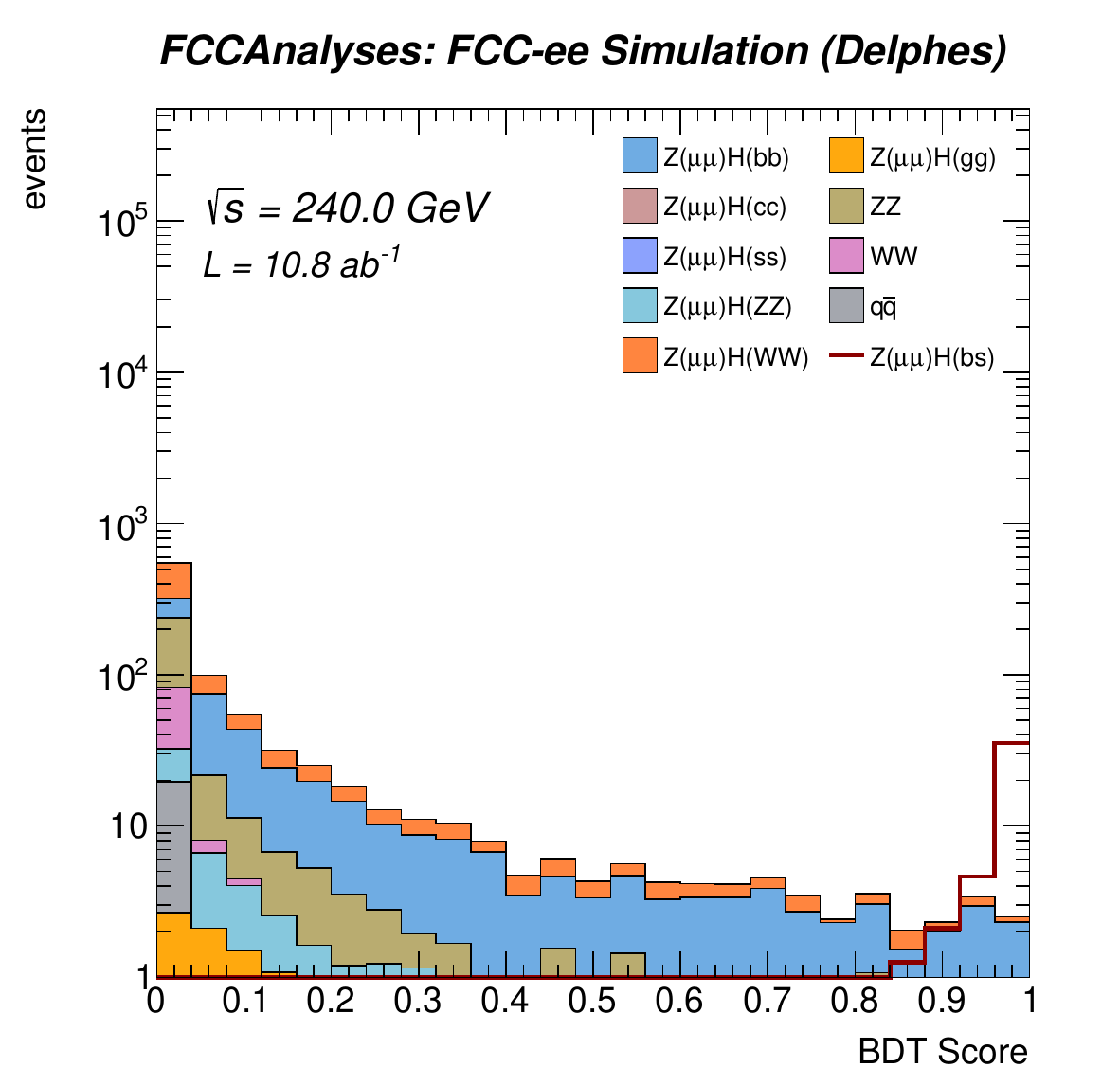}
    \caption{BDT classifier score distributions of the signal and background events
             for the \eebs (left) and \mumubs (right) signal channels after the 
             preselection and the further selection (before the BDT-score selection), 
             assuming $\mathcal{B}(H\to bs)=0.1\%$. All of the backgrounds not shown in this 
             figure are excluded by the preselection and the further selection.}
    \label{fig:mva_llqq}
\end{figure}

The BDT classifier score distributions after the preselection and the further selection 
(before the BDT-score selection) are shown for both channels in \autoref{fig:mva_llqq}.

The cutflow tables assuming $\mathcal{B}(H\to bs) = 0.1\%$ are given in \autoref{tab:cutflow_eebs} and 
\autoref{tab:cutflow_mumubs} for the signal channels \eebs and \mumubs, respectively.
A selection of BDT-score $> 0.9$
yields a signal significance of $5.7\sigma$ for the signal channel \eebs and $5.9\sigma$
for the signal channel \mumubs.
Here, we compute the signal significance Z using the approximation $Z=S/\sqrt{S+B}$, where
S and B are the number of signal and background events remaining after all selections, respectively. 

\begin{table}[htbp]
\raggedright
\footnotesize
\renewcommand{\arraystretch}{1.2}
\setlength{\tabcolsep}{6pt}
\caption{Cutflow for the signal channel \eebs showing the number of signal and background 
          events remaining after each selection step, assuming $\mathcal{B}(H\to bs)=0.1\%$ and 
          an integrated luminosity of $10.8$~\ab. The last column gives the approximate statistical 
          signal significance $Z = S/\sqrt{S+B}$. $ZH$ represents all $Z(e^+e^-)H(X\bar{X})$ 
          backgrounds with $X = b, c, s, Z, W, g, \tau$, and ``Other'' the sum of the $WW$, 
          $q\bar{q}$ and $\tau^+\tau^-$ backgrounds.}
\label{tab:cutflow_eebs}
\begin{tabular}{lccccc}
\toprule
Selection & \eebs & $ZZ$ & $ZH$ & Other & $Z$ \\
\midrule
Preselection & 65 & $6.8 \times 10^{5}$ & $6.0 \times 10^{4}$ & $4.2 \times 10^{5}$ & 0.06 \\
\midrule
$+\ \mathcal{P}(bs) > 0.2$ & 48 & $2.7 \times 10^{3}$ & 649 & 598 & 0.76 \\
$+\ \sqrt{d_{23}} < 50~\gev$ & 48 & $2.7 \times 10^{3}$ & 628 & 592 & 0.76 \\
$+\ 115 < M_{\mathrm{Recoil}} < 135~\gev$ & 46 & 187 & 563 & 125 & 1.52 \\
BDT-score $> 0.9$ & 38 & 1 & 6 & 0 & 5.66 \\
\bottomrule
\end{tabular}
\end{table}

\begin{table}[htbp]
\raggedright
\footnotesize
\renewcommand{\arraystretch}{1.2}
\setlength{\tabcolsep}{6pt}
\caption{Cutflow for the signal channel \mumubs showing the number of signal and background 
          events remaining after each selection step, assuming $\mathcal{B}(H\to bs)=0.1\%$ and 
          an integrated luminosity of $10.8$~\ab. The last column gives the approximate statistical 
          signal significance $Z = S/\sqrt{S+B}$. $ZH$ represents all $Z(\mu^+\mu^-)H(X\bar{X})$ 
          backgrounds with $X = b, c, s, Z, W, g, \tau$, and ``Other'' the sum of the $WW$, 
          $q\bar{q}$ and $\tau^+\tau^-$ backgrounds.}
\label{tab:cutflow_mumubs}
\begin{tabular}{lccccc}
\toprule
Selection & \mumubs & $ZZ$ & $ZH$ & Other & $Z$ \\
\midrule
Preselection & 68 & $7.1 \times 10^{5}$ & $6.2 \times 10^{4}$ & $4.0 \times 10^{5}$ & 0.06 \\
\midrule
$+\ \mathcal{P}(bs) > 0.2$ & 51 & $2.9 \times 10^{3}$ & 697 & 490 & 0.79 \\
$+\ \sqrt{d_{23}} < 50~\gev$ & 51 & $2.9 \times 10^{3}$ & 676 & 490 & 0.79 \\
$+\ 115 < M_{\mathrm{Recoil}} < 135~\gev$ & 50 & 193 & 618 & 70 & 1.64 \\
BDT-score $> 0.9$ & 41 & 1 & 6 & 0 & 5.92 \\
\bottomrule
\end{tabular}
\end{table}

\subsection{\nunubs Channel}

The signal channel \nunubs is characterised by a large missing momentum and the absence of 
large-momentum leptons, together with the presence of two different flavour jets from 
the Higgs decay. This channel plays the most important role in the $\mathcal{B}(H\to bs)$ 
measurement due to the relatively large $\mathcal{B}(Z\to\nu\bar{\nu})$ and its relatively clean 
event topology.
As preselection to extract the signal events from generated events efficiently, the following 
requirements are imposed on the generated events: (i) there must be less than two electrons and less 
than two muons with momentum $p > 20$~\gev, (ii) there is no isolated lepton (with relative cone isolation 
below 0.25), (iii) missing mass $m_{\text{miss}} \geq 60$~\gev, (iv) missing transverse momentum 
$p_T^{\text{miss}} \geq 10$~\gev, and (v) the jets are reconstructed in each event, after excluding 
the electrons and muons, using the same algorithm and requirements as for the \eebs and \mumubs channels. \\
In addition to this preselection, the following requirements are imposed as further selection to enhance 
the signal to background ratio: (i) the combined jet-flavour-tag score must satisfy 
$\mathcal{P}(bs) > 0.2$, (ii) the jet substructure parameter $\sqrt{d_{23}} < 50$~\gev, (iii) the 
reconstructed dijet invariant mass must lie within $115 < m_{jj} < 135$~\gev, and (iv) a requirement 
$|\cos\theta_{\text{miss}}| < 0.92$ to reduce backgrounds with missing momentum aligned 
along the beam axis due to ISR.

\begin{figure}[htbp]
    \centering
    \begin{subfigure}{0.48\linewidth}
        \centering
        \includegraphics[width=\linewidth]{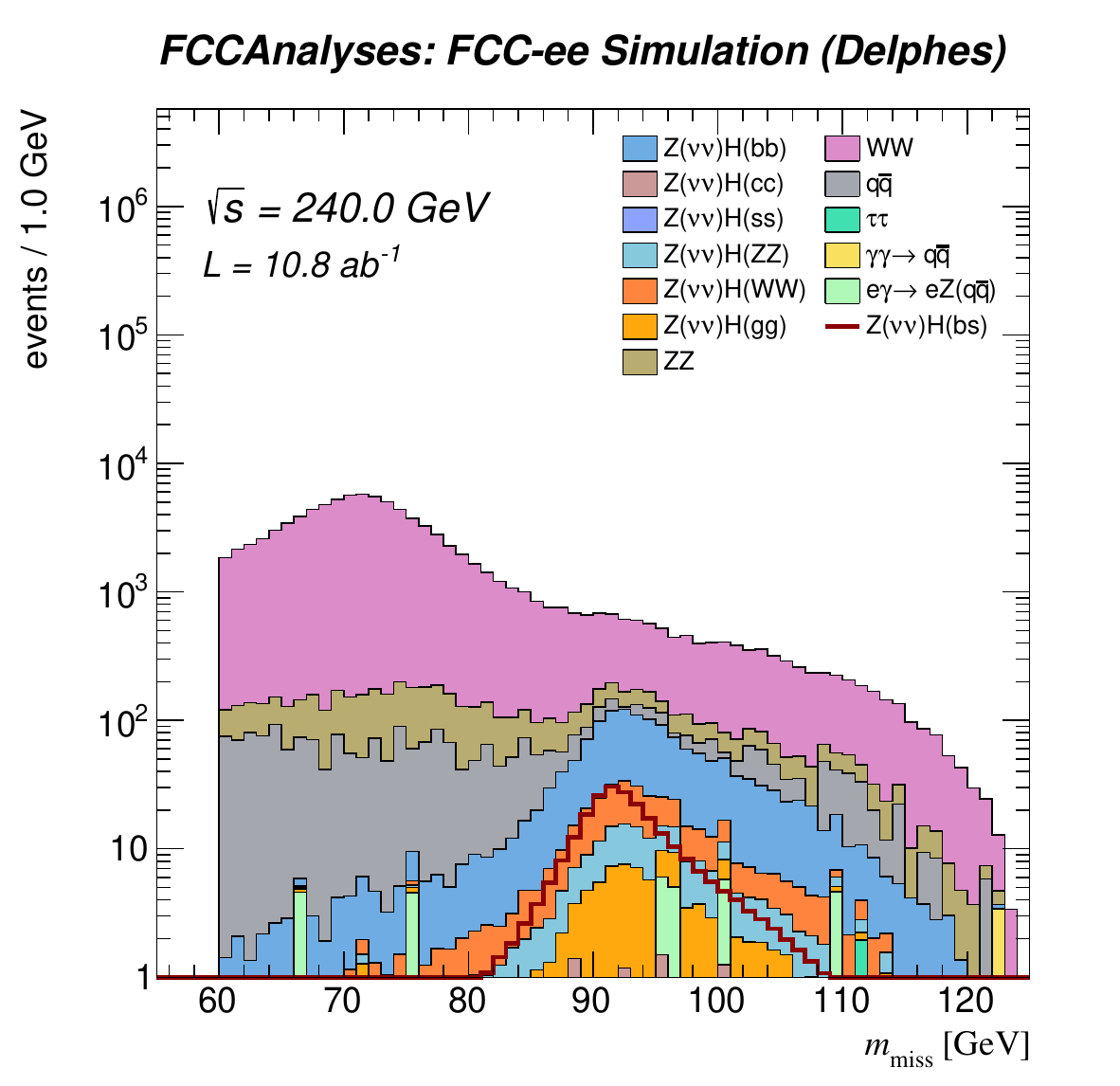}
    \end{subfigure}
    \hfill
    \begin{subfigure}{0.48\linewidth}
        \centering
        \includegraphics[width=\linewidth]{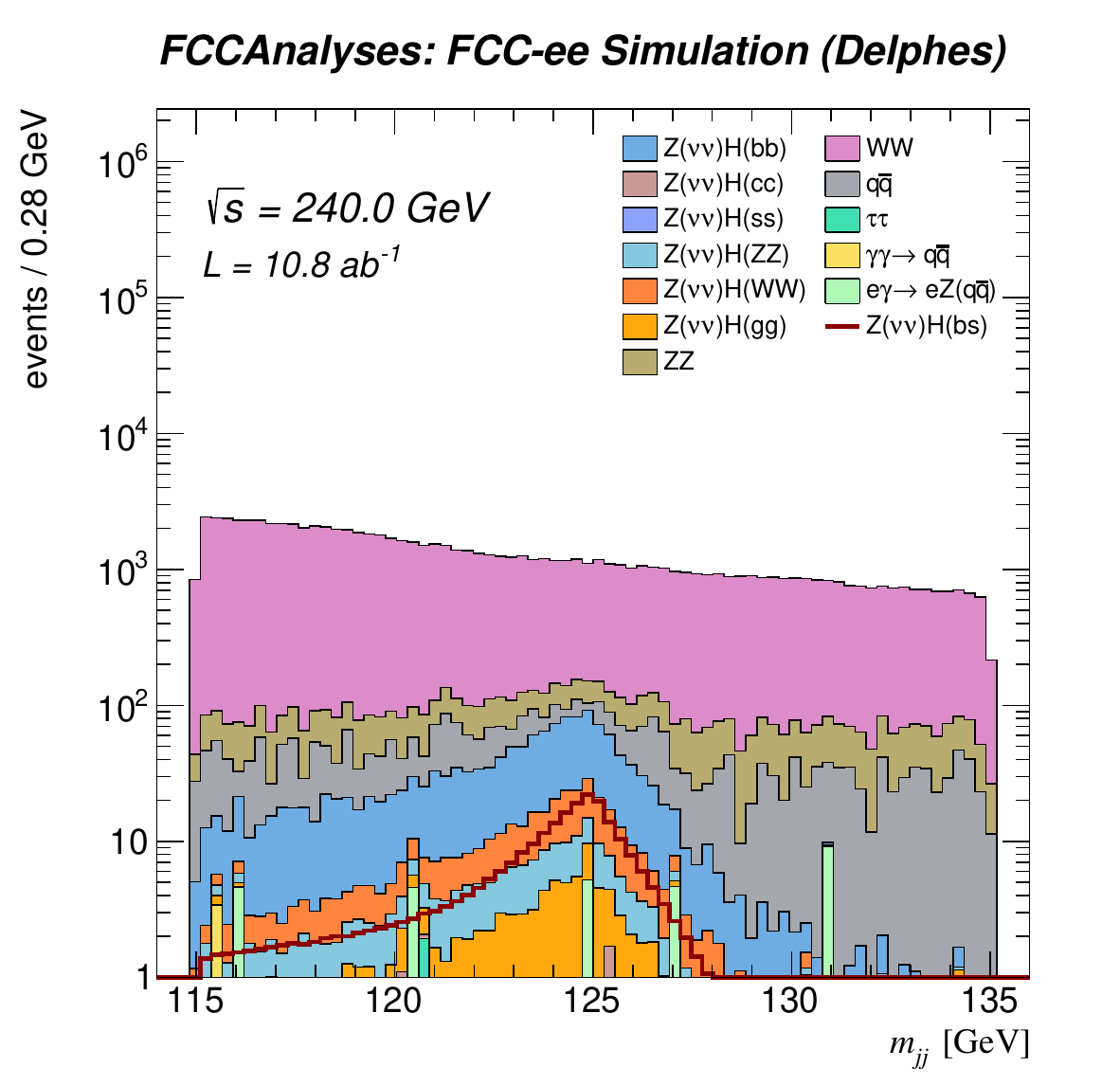}
    \end{subfigure}
    \begin{subfigure}{0.48\linewidth}
        \centering
        \includegraphics[width=\linewidth]{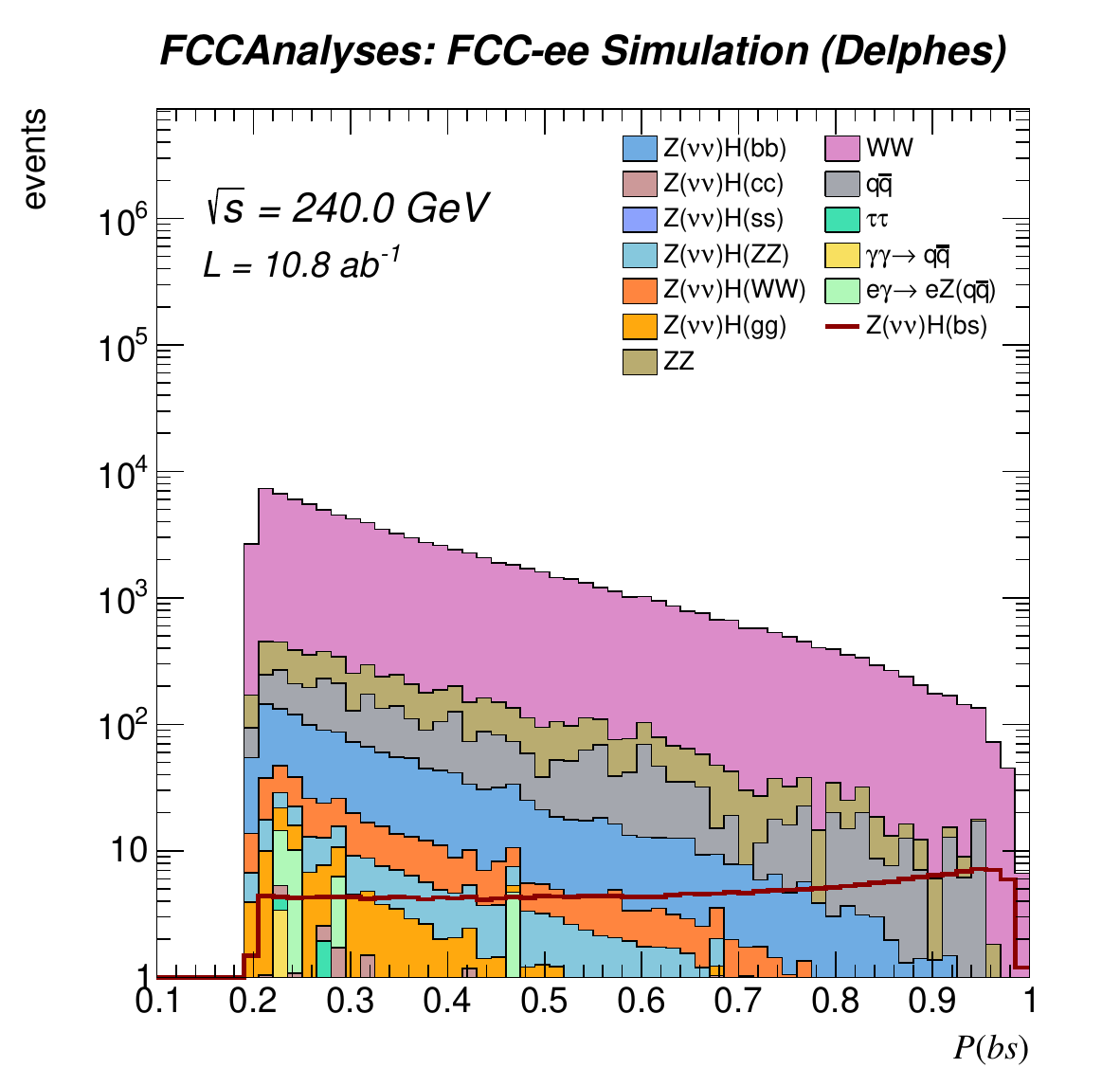}
    \end{subfigure}
    \hfill
    \begin{subfigure}{0.48\linewidth}
        \centering
        \includegraphics[width=\linewidth]{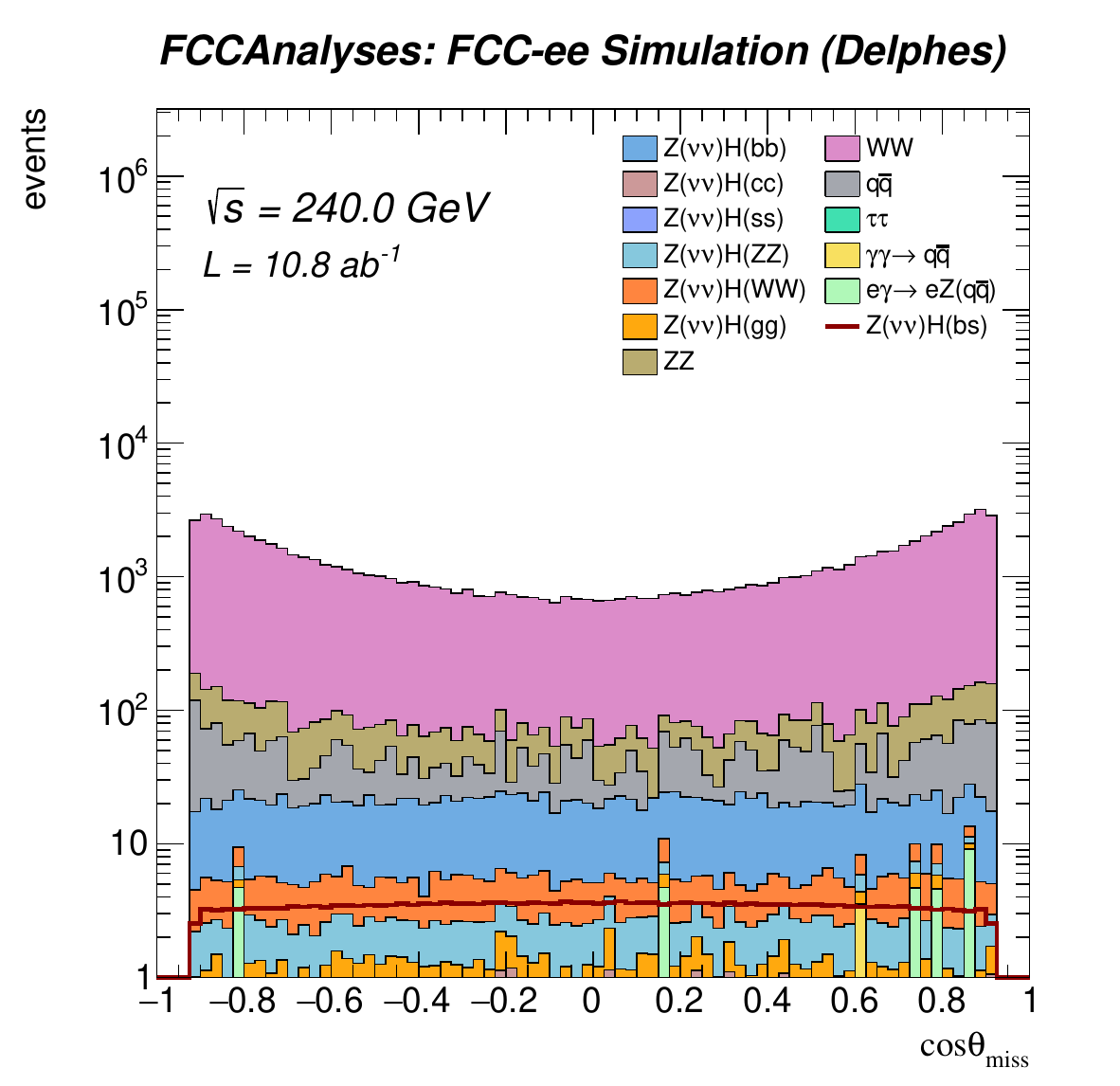}
    \end{subfigure}
    \caption{Distributions of the missing mass $m_{\text{miss}}$ (top left), dijet invariant 
     mass $m_{jj}$ (top right), $\mathcal{P}(bs)$ (bottom left), and $\cos\theta_{\text{miss}}$ 
     (bottom right) of the signal and background events for the signal channel \nunubs after the preselection and the further selection (before the BDT-score selection), assuming 
     $\mathcal{B}(H\to bs)=0.1\%$. All event distributions are normalised to the expected 
     total integrated luminosity 10.8 $ab^{-1}$, with signal and background overlaid on a logarithmic 
     scale. All of the backgrounds not shown in this figure have no events remaining 
     after the preselection and the further selection.}
    \label{fig:plots_vvqq}
\end{figure}

The distributions of $m_{\text{miss}}$, $m_{jj}$, $\mathcal{P}(bs)$, and 
$\cos\theta_{\text{miss}}$ of the MC-generated signal and background events remaining after 
the preselection and the further selection (before the BDT-score selection) are shown in 
\autoref{fig:plots_vvqq}, where $m_{\text{miss}}$ is the missing mass and 
$\theta_{\text{miss}}$ is the angle between the missing momentum vector and the beam $e^-$ momentum. 

The missing mass and dijet invariant mass distributions of the \nunubs signal events peak near 
the $Z$-boson and Higgs-boson masses respectively, providing good discrimination between 
signal and background.  The beam-induced backgrounds ($\gamma\gamma \to q\bar{q}$, 
$e^+\gamma \to e^+Z(q\bar{q})$, $\gamma e^- \to e^-Z(q\bar{q})$) and the $e^+e^- \to \tau^+\tau^-$ 
background, included in ``Other'' in the cutflow of \autoref{tab:cutflow_nunubs}, are strongly 
suppressed by the further selection and completely rejected by the BDT-score selection. 
The $Z(\nu\bar\nu)H(\tau^+\tau^-)$ and $\gamma\gamma \to \tau^+\tau^-$ backgrounds have no events 
remaining after the preselection and the further selection (see also \autoref{tab:stage1_backgrounds}).

\begin{figure}[bp]
    \centering
    \includegraphics[width=0.48\linewidth]{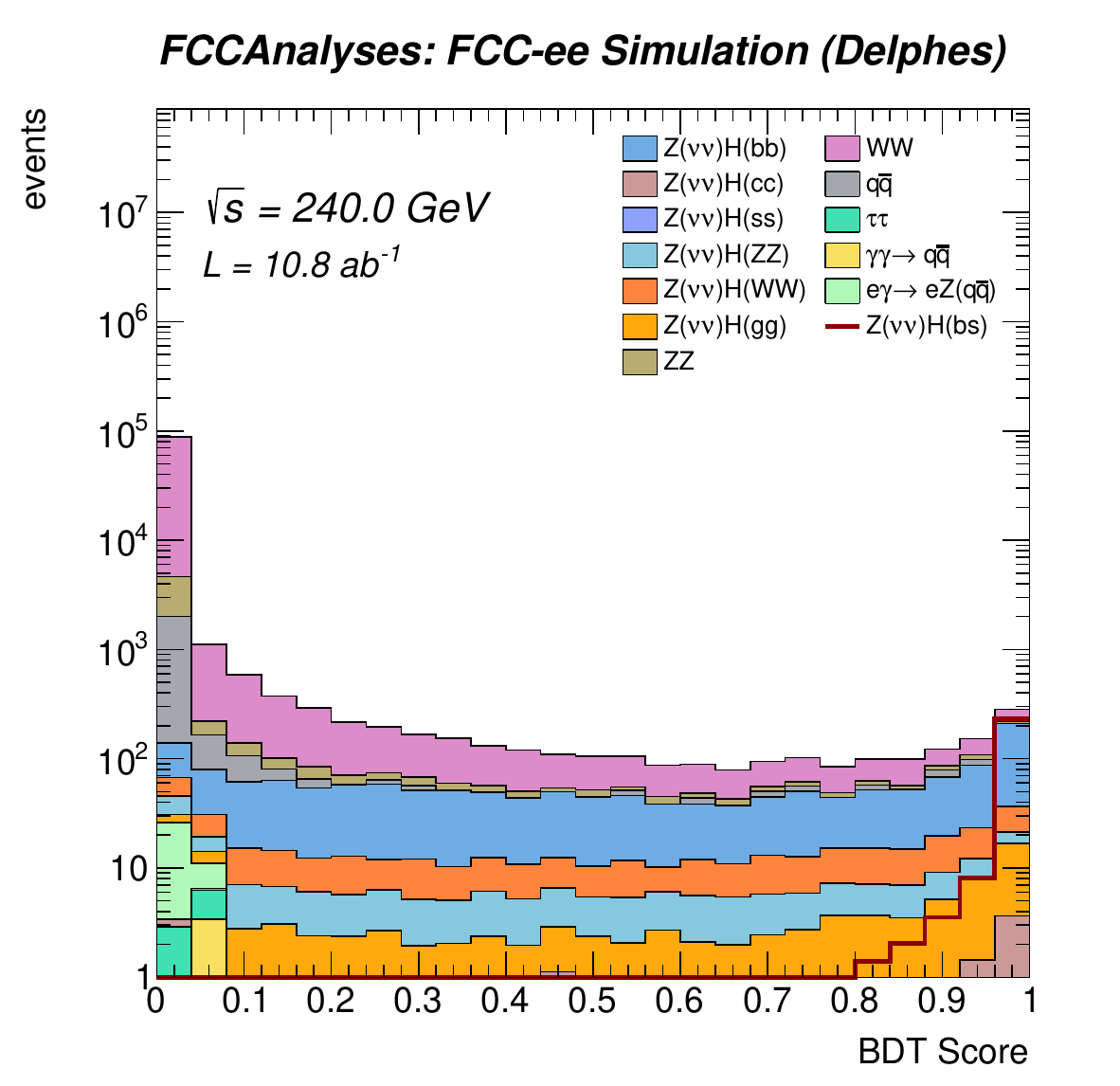}
    \caption{BDT classifier score distributions of the signal and background events 
             for the signal channel \nunubs after the preselection and the 
             further selection (before the BDT-score selection), assuming 
             $\mathcal{B}(H\to bs)=0.1\%$. All event distributions are normalised 
             to the expected total integrated luminosity 10.8 $ab^{-1}$, with signal and 
             background overlaid on a logarithmic scale. All of the backgrounds not shown 
             here have no events remaining after the preselection and the 
             further selection.}
             
    \label{fig:mva_vvqq}
\end{figure}

\begin{figure}[htbp]
    \centering
    \includegraphics[width=0.8\linewidth]{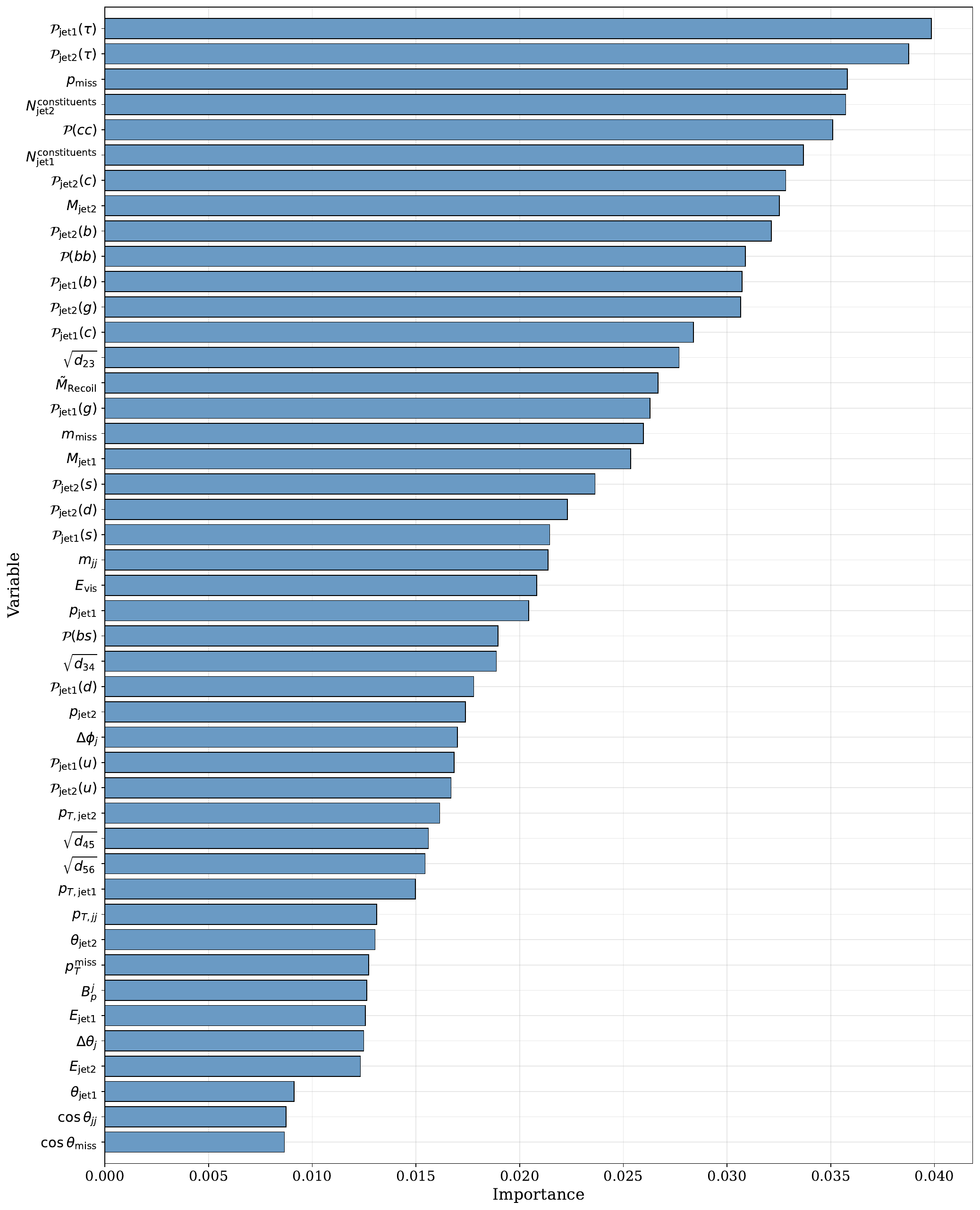}
    \caption{BDT input variable importances for the signal channel \nunubs obtained in the training with the hyperparameter setting of \autoref{tab:xgb_params}.
             The figure shows the importance of each input variable as evaluated by the BDT.}
    \label{fig:importance_vvqq}
\end{figure}

Following the same BDT strategy as for the \eebs and \mumubs signal channels, the BDT training 
is performed with the hyperparameter setting in \autoref{tab:xgb_params}. The BDT input variables 
for this signal channel \nunubs are listed in \autoref{tab:ml_vars_nunuqq}. The BDT classifier score 
distribution obtained in this way is shown in \autoref{fig:mva_vvqq}. The variable importances (weights) 
optimised by the BDT training are given in \autoref{fig:importance_vvqq}. The missing momentum $p_{\text{miss}}$, the jet constituent multiplicities 
$N_{\mathrm{jet1}}^{\mathrm{constituents}}$ and $N_{\mathrm{jet2}}^{\mathrm{constituents}}$, the combined jet-flavour-tag scores $\mathcal{P}(cc)$ and $\mathcal{P}(bb)$, and the individual jet-flavour-tag scores 
$\mathcal{P}_{\mathrm{jet1}}, \mathcal{P}_{\mathrm{jet2}}$ (in particular for $\tau$, $c$ and $b$) are the leading discriminating variables.

\begin{table}[htbp]
\raggedright
\footnotesize

\renewcommand{\arraystretch}{1.25}
\caption{The BDT input variables for the signal channel \nunubs.}
\label{tab:ml_vars_nunuqq}
\begin{tabular}{l l}
\toprule
\textbf{Group} & \textbf{Variables} \\
\midrule
Missing-momentum system
  & $p_{\text{miss}},\ p_T^{\text{miss}},\ m_{\text{miss}},\ \cos\theta_{\text{miss}},\ E_{\text{vis}}$ \\
Jet\,1 kinematics
  & $E_{\mathrm{jet1}},\ p_{\mathrm{jet1}},\ \theta_{\mathrm{jet1}},\ p_{T,\mathrm{jet1}},\ M_{\mathrm{jet1}},\ N_{\mathrm{jet1}}^{\mathrm{constituents}}$ \\
Jet\,2 kinematics
  & $E_{\mathrm{jet2}},\ p_{\mathrm{jet2}},\ \theta_{\mathrm{jet2}},\ p_{T,\mathrm{jet2}},\ M_{\mathrm{jet2}},\ N_{\mathrm{jet2}}^{\mathrm{constituents}}$ \\
Dijet topology
  & $\Delta\theta_j,\ \Delta\phi_j,\ B_p^j$ \\
Dijet kinematics \& recoil mass
  & $m_{jj},\ p_{T,jj},\ \cos\theta_{jj},\ \tilde{M}_\text{Recoil}$ \footnote{This variable 
    is defined by $\tilde{M}_\text{Recoil}^2 \equiv s + m_\text{miss}^2 - 2 E_\text{miss} \sqrt{s}$, 
    analogously to $M_\text{Recoil}$ of Eq.~\eqref{eq:recoil_mass}. 
    This variable is equal to $m_{jj}$ for the signal process \nunubs, but is not necessarily equal to $m_{jj}$ 
    for the background processes.} \\
Jet\,1 flavour-tag scores
  & $\mathcal{P}_{\mathrm{jet1}}(b),\ \mathcal{P}_{\mathrm{jet1}}(c),\ \mathcal{P}_{\mathrm{jet1}}(s),\
  \mathcal{P}_{\mathrm{jet1}}(u),\ \mathcal{P}_{\mathrm{jet1}}(d),\ \mathcal{P}_{\mathrm{jet1}}(g),\ 
  \mathcal{P}_{\mathrm{jet1}}(\tau)$ \\
Jet\,2 flavour-tag scores
  & $\mathcal{P}_{\mathrm{jet2}}(b),\ \mathcal{P}_{\mathrm{jet2}}(c),\ \mathcal{P}_{\mathrm{jet2}}(s),\
  \mathcal{P}_{\mathrm{jet2}}(u),\ \mathcal{P}_{\mathrm{jet2}}(d),\ \mathcal{P}_{\mathrm{jet2}}(g),\ 
  \mathcal{P}_{\mathrm{jet2}}(\tau)$ \\
Multi-jet flavour-tag scores
  & $\mathcal{P}(bs),\ \mathcal{P}(bb),\ \mathcal{P}(cc)$ \\
Durham jet-clustering scales
  & $\sqrt{d_{23}},\ \sqrt{d_{34}},\ \sqrt{d_{45}},\ \sqrt{d_{56}}$ \\
\bottomrule
\end{tabular}
\end{table}

The cutflow is given in \autoref{tab:cutflow_nunubs}. After a final selection 
of BDT-score $> 0.9$, a signal significance of $8.9\sigma$ is obtained.

\begin{table}[htbp]
\raggedright
\footnotesize
\renewcommand{\arraystretch}{1.2}
\setlength{\tabcolsep}{6pt}
\caption{Cutflow for the signal channel \nunubs showing the number of signal and background 
         events remaining after each selection step, assuming $\mathcal{B}(H\to bs)=0.1\%$ and an 
         integrated luminosity of $10.8$~\ab. The last column gives the approximate statistical signal 
         significance $Z = S/\sqrt{S+B}$. $ZH$ represents all $Z(\nu\bar{\nu})H(X\bar{X})$ backgrounds 
         with $X = b, c, s, Z, W, g, \tau$, and ``Other'' denotes the sum of the beam-induced 
         ($\gamma\gamma\to q\bar{q}$, $\gamma\gamma\to\tau^+\tau^-$, $e^+\gamma\to e^+Z(q\bar{q})$, 
         $\gamma e^-\to e^-Z(q\bar{q})$) and $\tau^+\tau^-$ backgrounds.}
\label{tab:cutflow_nunubs}
\begin{tabular}{lccccccc}
\toprule
Selection & \nunubs & $ZZ$ & $WW$ & $q\bar{q}$ & $ZH$ & Other & $Z$ \\
\midrule
Preselection & 467 & $3.7 \times 10^{6}$ & $1.3 \times 10^{7}$ & $9.7 \times 10^{6}$ & $4.3 \times 10^{5}$ & $1.5 \times 10^{7}$ & 0.07 \\
\midrule
$+\ \mathcal{P}(bs) > 0.2$ & 349 & $2.8 \times 10^{4}$ & $7.3 \times 10^{5}$ & $1.1 \times 10^{5}$ & $4.0 \times 10^{3}$ & $6.4 \times 10^{3}$ & 0.37 \\
$+\ \sqrt{d_{23}} < 50~\gev$ & 346 & $2.7 \times 10^{4}$ & $7.2 \times 10^{5}$ & $1.0 \times 10^{5}$ & $3.8 \times 10^{3}$ & $6.3 \times 10^{3}$ & 0.37 \\
$+\ 115 < m_{jj} < 135~\gev$ & 270 & $3.5 \times 10^{3}$ & $1.1 \times 10^{5}$ & $3.4 \times 10^{3}$ & $1.6 \times 10^{3}$ & 111 & 0.78 \\
$+\ |\cos\theta_{\mathrm{miss}}| < 0.92$ & 254 & $2.9 \times 10^{3}$ & $8.7 \times 10^{4}$ & $2.1 \times 10^{3}$ & $1.5 \times 10^{3}$ & 37 & 0.83 \\
BDT-score $> 0.9$ & 243 & 25 & 120 & 17 & 334 & 0 & 8.94 \\
\bottomrule
\end{tabular}
\end{table}

\begin{table*}[hbp]
\raggedright
\footnotesize
\renewcommand{\arraystretch}{1.2}
\setlength{\tabcolsep}{6pt}
\caption{Cutflow for the signal channel \qqbs showing the number of signal and 
          background events remaining after each selection step, assuming $\mathcal{B}(H\to bs)=0.1\%$ 
          and an integrated luminosity of $10.8$~\ab. The last column gives the approximate statistical 
          signal significance $Z = S/\sqrt{S+B}$. The signal \qqbs includes the decays 
          $Z \to b\bar{b},\, c\bar{c},\, s\bar{s},\, u\bar{u},\, d\bar{d},\, \tau^+\tau^-$, where 
          $\tau^+\tau^-$ decay hadronically. $ZH$ represents all $Z(q\bar{q})H(X\bar{X})$ and 
          $Z(\tau^+\tau^-)H(X\bar{X})$ backgrounds with $X = b, c, s, Z, W, g, \tau$ , and 
          ``Other'' the sum of the beam-induced and $e^+e^-\to\tau^+\tau^-$ backgrounds.}
\label{tab:qqqq_cutflow}
\begin{tabular}{lccccccc}
\toprule
Selection & \qqbs & $ZZ$ & $WW$ & $q\bar{q}$ & $ZH$ & Other & $Z$ \\
\midrule
Preselection & $1.6 \times 10^{3}$ & $7.4 \times 10^{6}$ & $9.4 \times 10^{7}$ & $4.7 \times 10^{8}$ & $1.3 \times 10^{6}$ & $3.9 \times 10^{7}$ & 0.07 \\
\midrule
$+\ \mathcal{P}_{j_3 j_4}(bs) > 0.2$ & 800 & $4.6 \times 10^{5}$ & $1.7 \times 10^{6}$ & $9.7 \times 10^{6}$ & $7.5 \times 10^{4}$ & $1.7 \times 10^{6}$ & 0.22 \\
$+\ \sqrt{d_{34}} > 15~\gev$ & 743 & $3.7 \times 10^{5}$ & $8.9 \times 10^{5}$ & $6.0 \times 10^{5}$ & $6.8 \times 10^{4}$ & $1.3 \times 10^{4}$ & 0.53 \\
$+\ 81 < m_Z < 101~\gev$ & 546 & $1.5 \times 10^{5}$ & $1.8 \times 10^{5}$ & $1.1 \times 10^{5}$ & $3.5 \times 10^{4}$ & 45 & 0.79 \\
$+\ 115 < \bar{M}_{\mathrm{Recoil}} < 135~\gev$ & 483 & $6.8 \times 10^{4}$ & $5.5 \times 10^{4}$ & $4.9 \times 10^{4}$ & $1.8 \times 10^{4}$ & 14 & 1.11 \\
BDT-score $> 0.9$ & 411 & 369 & 401 & 130 & 570 & 0 & 9.48 \\
\bottomrule
\end{tabular}
\end{table*}

\subsection{\qqbs Channel}

In our \qqbs signal channel analysis, the signal events 
include the decays $Z \to b\bar{b},\, c\bar{c},\, s\bar{s},\, u\bar{u},\, d\bar{d},
\, \tau^+\tau^-$, where $\tau^+\tau^-$ decay hadronically.
As preselection, generated events are required to have less than two electrons 
and less than two muons with momentum $p > 20$~\gev, no isolated lepton (with relative 
cone isolation below 0.25), and missing mass $m_{\text{miss}} < 60$~\gev. The jets are reconstructed 
in each event, after excluding the electrons and muons, using the Durham $k_T$ algorithm 
with $N_{\rm jet} = 4$, yielding four jets in the final state. To identify which jet pairs originate 
from the $Z$-boson and Higgs-boson decays, we construct a $\chi^2$ minimisation variable as follows:

\begin{equation}
\chi^2 = (M_{j_1 j_2} - M_Z)^2 + (M_{j_3 j_4} - M_H)^2
\end{equation}

\noindent with $M_Z = 91.2$~\gev and $M_H = 125$~\gev, where the 
combination with the lowest $\chi^2$ value is taken as the $Z$-boson 
and Higgs-boson decay candidate pairing $j^Z_1 j^Z_2$ and $j^H_3 j^H_4$, respectively. 
We rename the $j^Z_1 j^Z_2$ and $j^H_3 j^H_4$ as $j_1 j_2$ and $j_3 j_4$, respectively in the following. \\
In addition to the preselection, the following requirements are imposed as further selection 
to enhance the signal to background ratio: (i) the combined jet-flavour-tag score of the H-candidate 
jet pair, $\mathcal{P}_{j_3 j_4}(bs)(= \mathcal{P}_{j_3}(b) \mathcal{P}_{j_4}(s) + 
\mathcal{P}_{j_3}(s) \mathcal{P}_{j_4}(b)) > 0.2$, (ii) the Durham clustering scale $\sqrt{d_{34}} > 15$~\gev, 
(iii) the invariant mass of the $Z$-candidate jet pair is required to be in $81 < m_{j_1 j_2} < 101$~\gev, and 
finally (iv) the recoil mass against the $Z$-candidate jet pair $j_1 j_2$, $\bar{M}_\text{Recoil}$, defined 
analogously to $M_\text{Recoil}$ of Eq.~\eqref{eq:recoil_mass} by $\bar{M}_\text{Recoil}^2 
\equiv s + m_{j_1 j_2}^2 - 2 E_{j_1 j_2} \sqrt{s}$, is required to lie within $115 < \bar{M}_\text{Recoil} < 135$~\gev.

\begin{figure}[htbp]
    \centering
    \begin{subfigure}{0.48\linewidth}
        \centering
        \includegraphics[width=\linewidth]{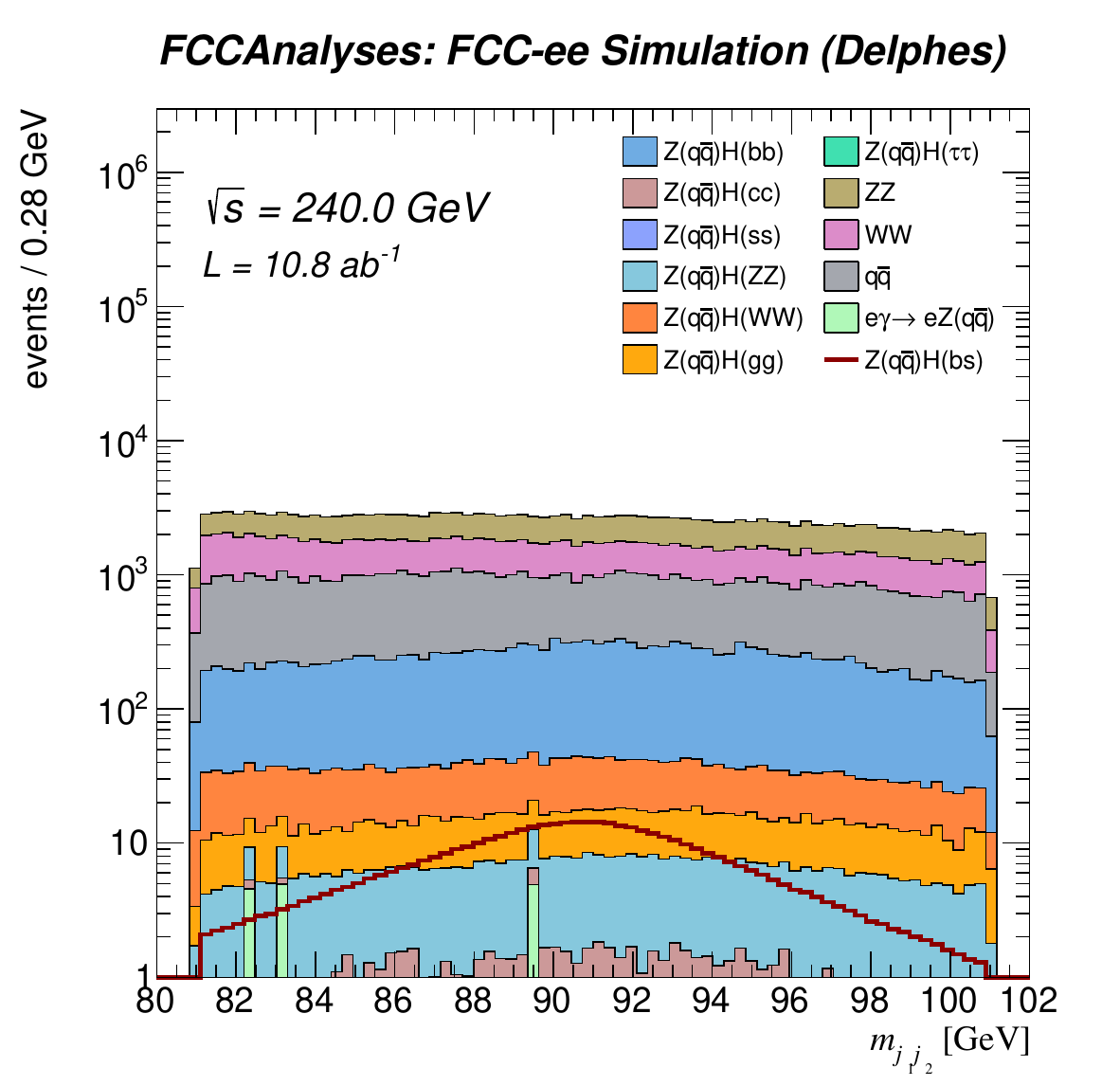}
    \end{subfigure}
    \hfill
    \begin{subfigure}{0.48\linewidth}
        \centering
        \includegraphics[width=\linewidth]{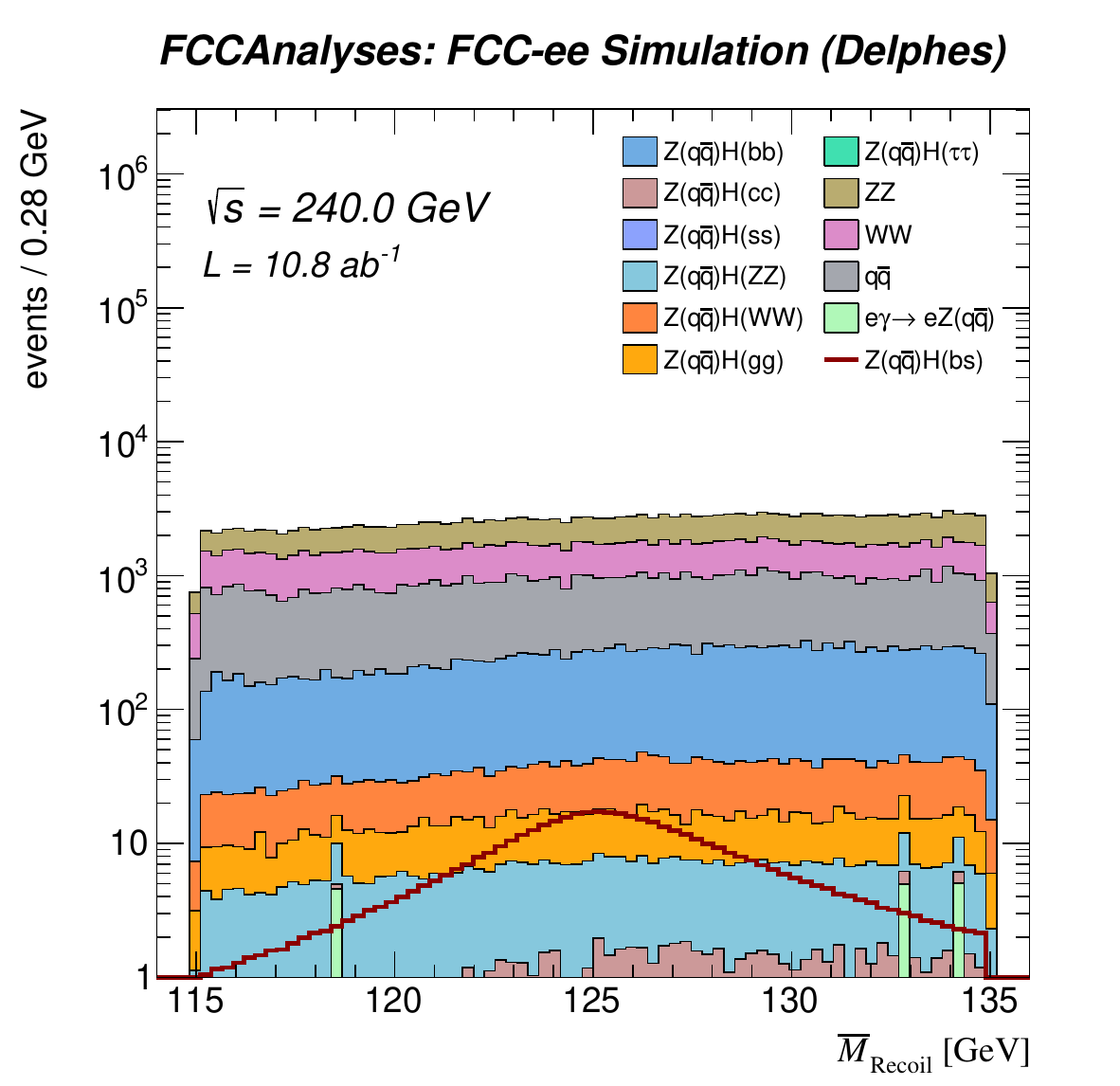}
    \end{subfigure}
    \par\medskip
    \begin{subfigure}{0.48\linewidth}
        \centering
        \includegraphics[width=\linewidth]{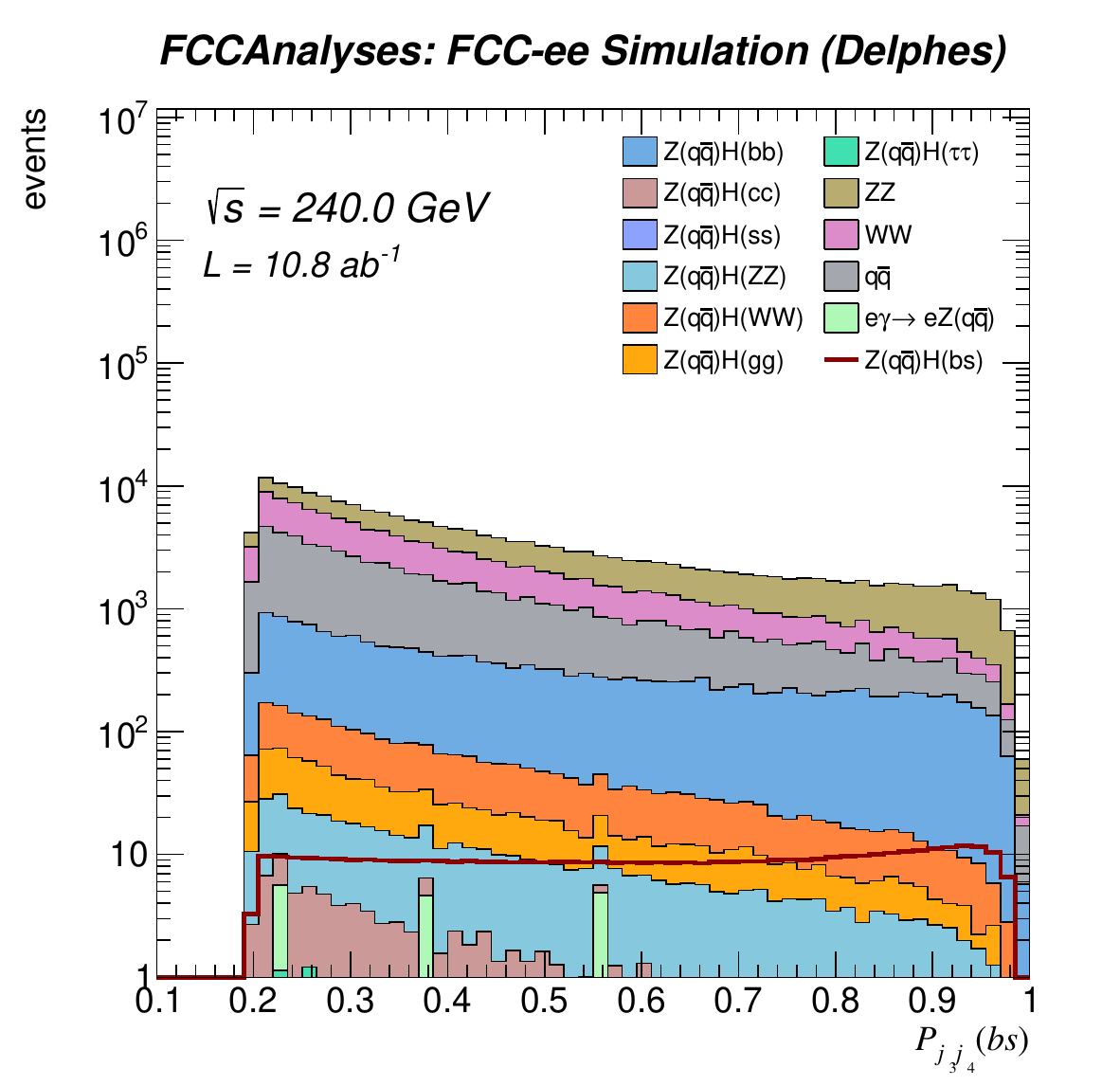}
    \end{subfigure}
    \begin{subfigure}{0.48\linewidth}
        \centering
        \includegraphics[width=\linewidth]{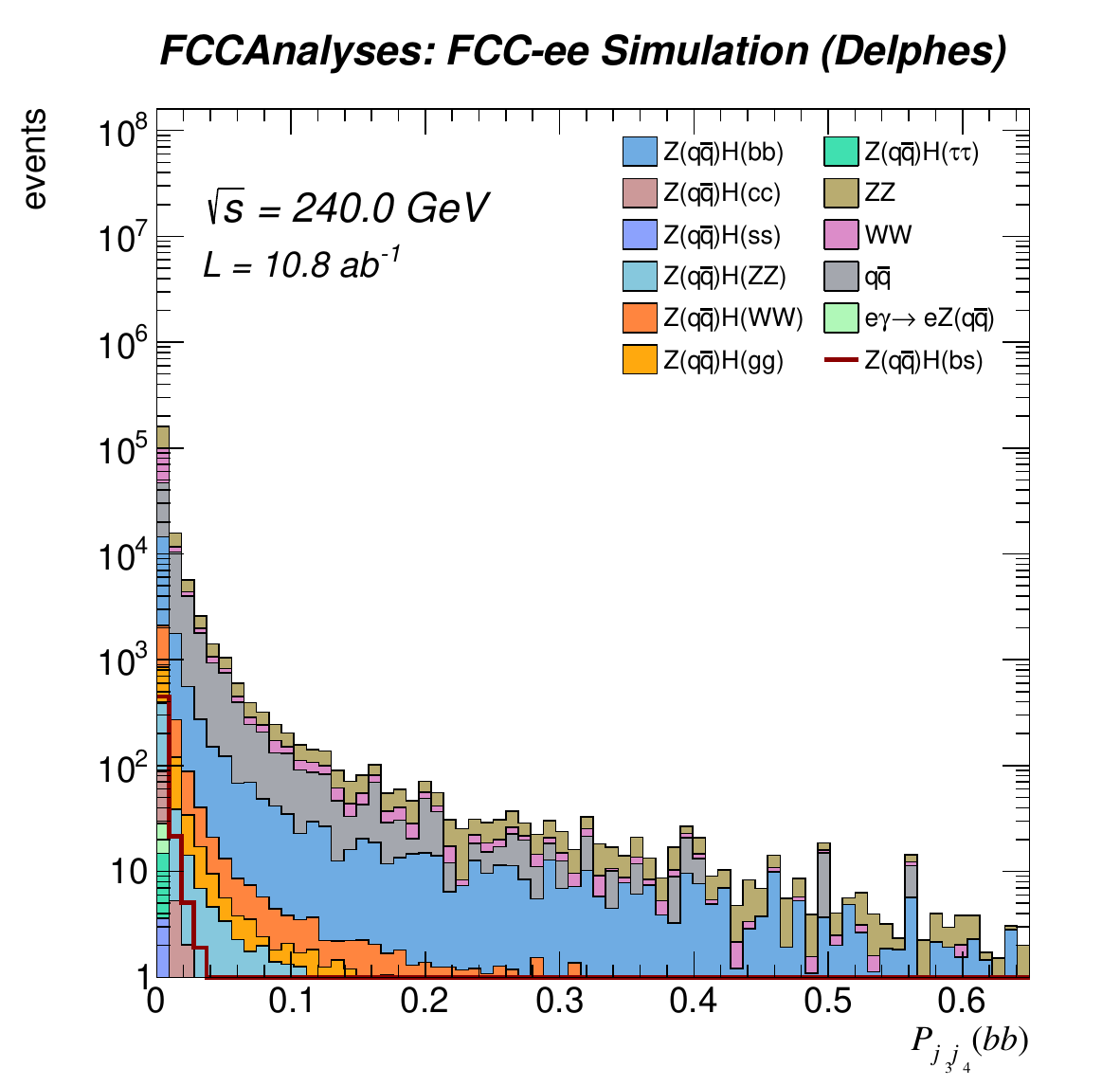}
    \end{subfigure}
\caption{Distributions of the $Z$-boson candidate dijet invariant mass $m_{j_1 j_2}$, 
         the recoil mass $\bar{M}_\text{Recoil}$ against the $Z$-boson candidate dijet,
         $\mathcal{P}_{j_3 j_4}(bs)$ and $\mathcal{P}_{j_3 j_4}(bb)$ for the signal 
         and background events (generated for 10.8$ab^{-1}$) remaining after the 
         preselection and the further selection (before the BDT-score selection) 
         assuming $\mathcal{B}(H\to bs)=0.1\%$. The backgrounds not shown in this figure 
         have no events remaining after the preselection and the further selection.} 
\label{fig:plots_qqqq}
\end{figure}

\autoref{fig:plots_qqqq} shows the distributions of $m_{j_1 j_2}$, $\bar{M}_\text{Recoil}$, 
$\mathcal{P}_{j_3 j_4}(bs)$ and $\mathcal{P}_{j_3 j_4}(bb)$ for the signal and background events 
(generated for 10.8$ab^{-1}$) remaining after the preselection and the further selection 
(before the BDT-score selection) assuming $\mathcal{B}(H\to bs)=0.1\%$, 
where $\mathcal{P}_{j_3 j_4}(bb) = \mathcal{P}_{j_3}(b) \mathcal{P}_{j_4}(b)$.

\begin{figure}[htbp]
    \centering
    \includegraphics[width=0.74\linewidth]{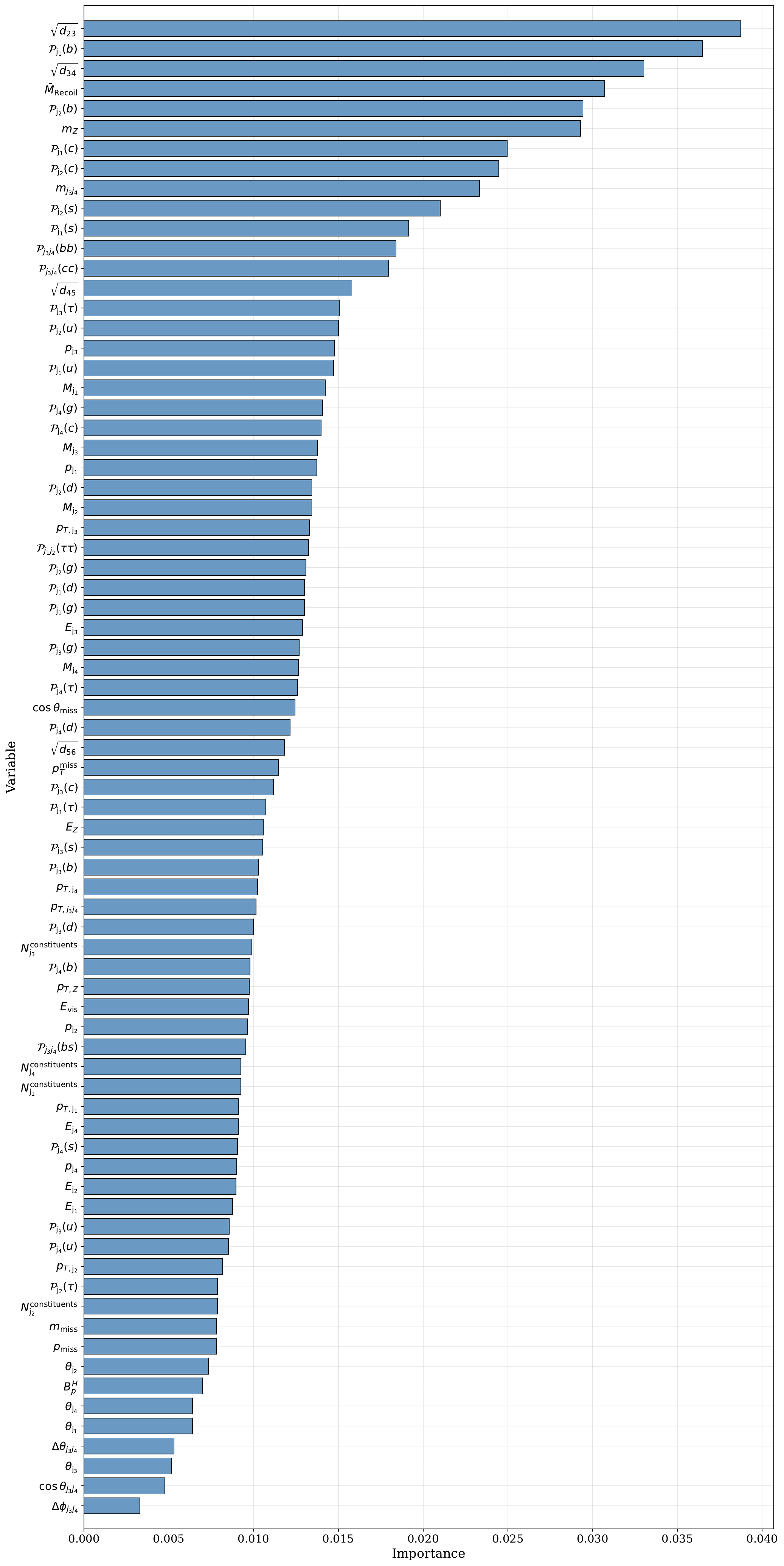}
    \caption{BDT input variable importances for the signal channel \qqbs obtained in the training with the hyperparameter setting of \autoref{tab:xgb_params}.
             The figure shows the importance of each input variable as evaluated by the BDT.}
    \label{fig:importance_qqqq}
\end{figure}

Following the same BDT strategy as for the other channels, the BDT training is performed using 
the hyperparameter setting of \autoref{tab:xgb_params}. The BDT input variables (features) used for the 
\qqbs signal channel are listed in \autoref{tab:ml_vars_qqqq}. The optimal input variable 
importances (weights) obtained by the BDT training using the hyperparameter setting of 
\autoref{tab:xgb_params} for the \qqbs signal channel are shown in \autoref{fig:importance_qqqq}.  
The leading discriminating variables are the Durham clustering scales $\sqrt{d_{23}}$, $\sqrt{d_{34}}$, 
the individual jet-flavour-tag scores $\mathcal{P}_{\mathrm{j_1}}(b)$, $\mathcal{P}_{\mathrm{j_2}}(b)$, 
$\mathcal{P}_{\mathrm{j_1}}(c)$, $\mathcal{P}_{\mathrm{j_2}}(c)$, $\mathcal{P}_{\mathrm{j_1}}(s)$, 
$\mathcal{P}_{\mathrm{j_2}}(s)$, the combined jet-flavour-tag scores $\mathcal{P}_{j_3 j_4}(bb)$, 
$\mathcal{P}_{j_3 j_4}(cc)$, and the dijet invariant masses $m_Z(= m_{j_1 j_2})$, $m_{j_3 j_4}$, 
$\bar{M}_\text{Recoil}$.

\begin{table}[bp]
\raggedright
\footnotesize

\renewcommand{\arraystretch}{1.25}
\caption{The BDT input variables for the \qqbs signal channel.
          For the Variable Group ``$Z$ boson \& recoil mass'', $Z$ presents the $Z$-boson 
          candidate jet pair $j_1 j_2$, e.g. $m_Z = m_{j_1 j_2}$.}
\label{tab:ml_vars_qqqq}
\begin{tabular}{l l}
\toprule
\textbf{Variable Group} & \textbf{Variables} \\
\midrule
Missing-momentum system
  & $p_{\text{miss}},\ p_T^{\text{miss}},\ m_{\text{miss}},\ \cos\theta_{\text{miss}},\ E_{\text{vis}}$ \\
$Z$ boson \& recoil mass
  & $m_Z,\ E_Z,\ p_{T,Z},\ \bar{M}_\text{Recoil}$ \footnote{This variable 
    is defined by $\bar{M}_\text{Recoil}^2 \equiv s + m_{j_1 j_2}^2 - 2 E_{j_1 j_2} \sqrt{s}$, 
    analogously to $M_\text{Recoil}$ of Eq.~\eqref{eq:recoil_mass}. 
    This variable is equal to the Higgs-candidate dijet invariant mass $m_{j_3 j_4}$ for the signal 
    process \qqbs, but is not necessarily equal to $m_{j_3 j_4}$ for the background processes.} \\
Jet\,1 kinematics
  & $E_{\mathrm{j_1}},\ p_{\mathrm{j_1}},\ \theta_{\mathrm{j_1}},\ p_{T,\mathrm{j_1}},
  \ M_{\mathrm{j_1}},\ N_{\mathrm{j_1}}^{\mathrm{constituents}}$ \\
Jet\,2 kinematics
  & $E_{\mathrm{j_2}},\ p_{\mathrm{j_2}},\ \theta_{\mathrm{j_2}},\ p_{T,\mathrm{j_2}}
  ,\ M_{\mathrm{j_2}},\ N_{\mathrm{j_2}}^{\mathrm{constituents}}$ \\
Jet\,3 kinematics
  & $E_{\mathrm{j_3}},\ p_{\mathrm{j_3}},\ \theta_{\mathrm{j_3}},\ p_{T,\mathrm{j_3}}
  ,\ M_{\mathrm{j_3}},\ N_{\mathrm{j_3}}^{\mathrm{constituents}}$ \\
Jet\,4 kinematics
  & $E_{\mathrm{j_4}},\ p_{\mathrm{j_4}},\ \theta_{\mathrm{j_4}},\ p_{T,\mathrm{j_4}}
  ,\ M_{\mathrm{j_4}},\ N_{\mathrm{j_4}}^{\mathrm{constituents}}$ \\
Higgs-candidate dijet topology
  & $\Delta\theta_{j_3 j_4},\ \Delta\phi_{j_3 j_4},\ B_p^H$\footnote{This variable 
  represents the difference of the individual jet transverse momenta of $j_3 j_4$ divided by their sum.} \\
Higgs-candidate dijet kinematics
  & $m_{j_3 j_4},\ p_{T,j_3 j_4},\ \cos\theta_{j_3 j_4}$ \\
Jet\,1 flavour-tag scores
  & $\mathcal{P}_{\mathrm{j_1}}(b),\ \mathcal{P}_{\mathrm{j_1}}(c),\ \mathcal{P}_{\mathrm{j_1}}(s),\
  \mathcal{P}_{\mathrm{j_1}}(u),\ \mathcal{P}_{\mathrm{j_1}}(d),\ \mathcal{P}_{\mathrm{j_1}}(g),\ 
  \mathcal{P}_{\mathrm{j_1}}(\tau)$ \\
Jet\,2 flavour-tag scores
  & $\mathcal{P}_{\mathrm{j_2}}(b),\ \mathcal{P}_{\mathrm{j_2}}(c),\ \mathcal{P}_{\mathrm{j_2}}(s),\
  \mathcal{P}_{\mathrm{j_2}}(u),\ \mathcal{P}_{\mathrm{j_2}}(d),\ \mathcal{P}_{\mathrm{j_2}}(g),\ 
  \mathcal{P}_{\mathrm{j_2}}(\tau)$ \\
Jet\,3 flavour-tag scores
  & $\mathcal{P}_{\mathrm{j_3}}(b),\ \mathcal{P}_{\mathrm{j_3}}(c),\ \mathcal{P}_{\mathrm{j_3}}(s),\
  \mathcal{P}_{\mathrm{j_3}}(u),\ \mathcal{P}_{\mathrm{j_3}}(d),\ \mathcal{P}_{\mathrm{j_3}}(g),\ 
  \mathcal{P}_{\mathrm{j_3}}(\tau)$ \\
Jet\,4 flavour-tag scores
  & $\mathcal{P}_{\mathrm{j_4}}(b),\ \mathcal{P}_{\mathrm{j_4}}(c),\ \mathcal{P}_{\mathrm{j_4}}(s),\
  \mathcal{P}_{\mathrm{j_4}}(u),\ \mathcal{P}_{\mathrm{j_4}}(d),\ \mathcal{P}_{\mathrm{j_4}}(g),\ 
  \mathcal{P}_{\mathrm{j_4}}(\tau)$ \\
Multi-jet flavour-tag scores
  & $\mathcal{P}_{j_3 j_4}(bs),\ \mathcal{P}_{j_3 j_4}(bb),\ \mathcal{P}_{j_3 j_4}(cc)
  ,\ \mathcal{P}_{j_1 j_2}(\tau\tau)$ \\
Durham jet-clustering scales
  & $\sqrt{d_{23}},\ \sqrt{d_{34}},\ \sqrt{d_{45}},\ \sqrt{d_{56}}$ \\
\bottomrule
\end{tabular}
\end{table}

\begin{figure}[htbp]
    \centering
    \includegraphics[width=0.48\linewidth]{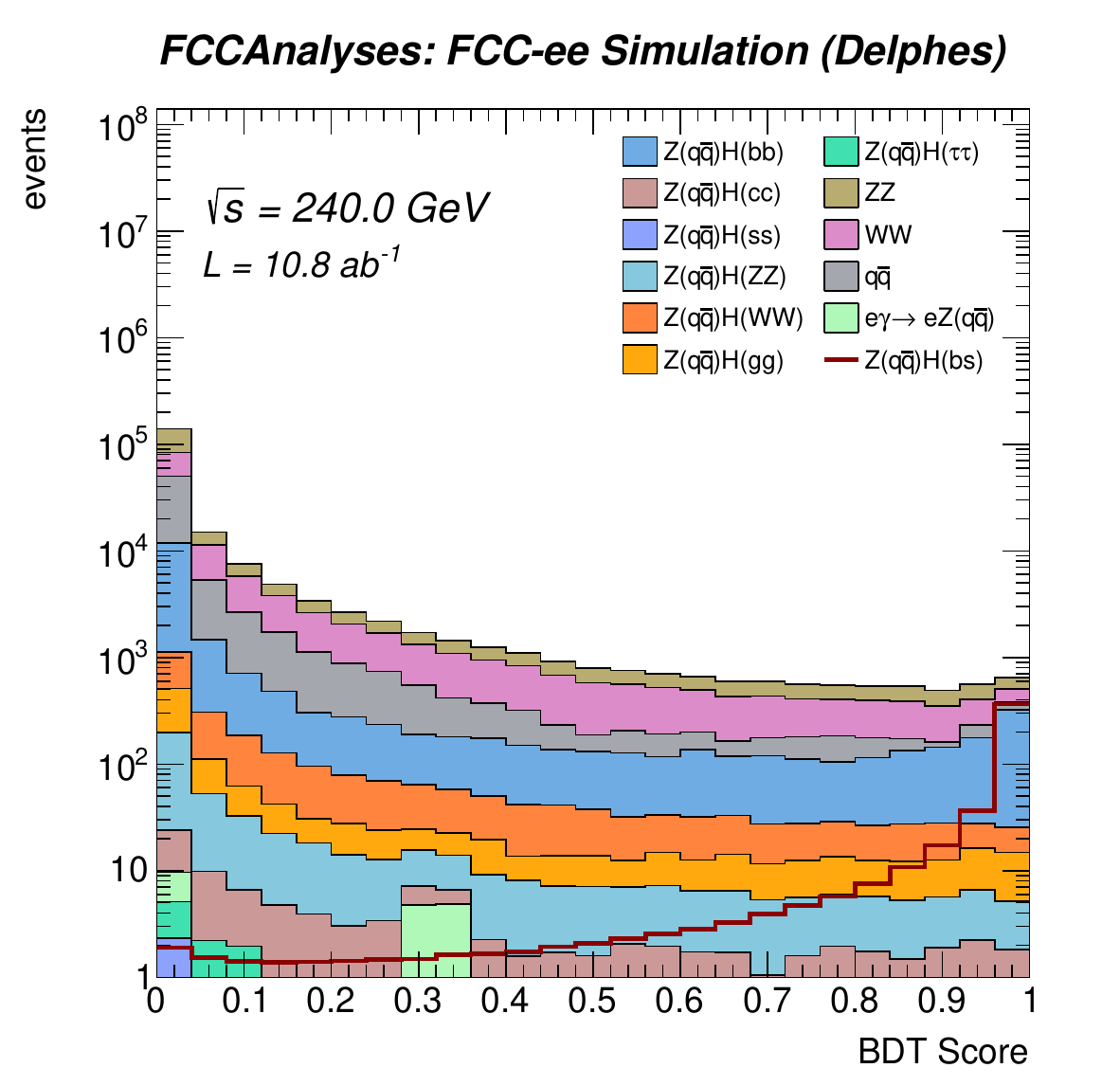}
    \caption{BDT classifier score distributions of the signal and background events 
             (generated for 10.8$ab^{-1}$) for the \qqbs signal channel remaining 
             after the preselection and the further selection (before the BDT-score selection), 
             assuming $\mathcal{B}(H\to bs)=0.1\%$. The backgrounds not shown in this figure 
             have no events remaining after the preselection and the further selection.}
    \label{fig:mva_qqqq}
\end{figure}

\autoref{fig:mva_qqqq} shows the BDT classifier score distributions of the signal 
and background events for the \qqbs signal channel remaining after the preselection and 
the further selection (before the BDT-score selection), assuming $\mathcal{B}(H\to bs)=0.1\%$. 
The cutflow for the signal channel \qqbs is given in \autoref{tab:qqqq_cutflow}.
A final selection of BDT-score $> 0.9$ yields a signal significance of $9.5\sigma$ 
, making \qqbs the most sensitive individual signal channel in the analysis assuming 
$\mathcal{B}(H\to bs) = 0.1\%$.

\section{Statistical Analysis}\label{sec:results}

In estimating the expected upper bound on $\mathcal{B}(H\to bs)$ and the expected uncertainty of 
$\mathcal{B}(H\to bs)$ measurement, we use the BDT score distribution of the events remaining 
 after all event selections mentioned in the previous sections are applied.
The statistical treatment in the combined-channel analysis presented here is carried out 
using the \textsc{CMS Combine} software~\cite{CMS:2024onh}.

As for the statistical uncertainties, Monte Carlo statistical uncertainties from the finite size 
of the simulated event samples~\cite{Barlow:1993dm} are incorporated in our analysis using the
\texttt{autoMCStats} feature of the \textsc{CMS Combine} software. 

As for the systematic uncertainties, we evaluate the systematic uncertainty due to uncertainty of the 
overall normalisation of the signal and background cross sections for $0\%$, $\pm5\%$ 
and $\pm10\%$ uncertainty scenarios. This normalisation systematic uncertainty is modelled 
in the likelihood by log-normal nuisance parameters: one for the signal, one for the $ZH$ backgrounds, and one for all other backgrounds ($ZZ$, $WW$, $q\bar{q}$, $\tau^+\tau^-$ and beam-induced), each with the same assumed uncertainty and each fully correlated across the four channels in the combination.
Shape systematic uncertainties such as the ones arising from selection of events, 
or from jet-flavour tagging, among other are not considered in this analysis. 
The systematic uncertainty due to luminosity uncertainty~\cite{Dam:2021sdj} is not considered either.\footnote{
As for beam energy spread, see~\cite{Li:2025kjy}.}
Notice that the luminosity uncertainty of $\pm O(1)\%$ could be absorbed (included) in the 
overall normalisation uncertainty of the signal and background cross sections of $\pm O(5)\%$. 

Eventually, we should perform a full detector simulation with a realistic IDEA detector concept.

The background event samples were scaled to the background process 
cross sections given in~\cite{FCC_EE_IDEA_Winter2023} and the integrated 
luminosity of $10.8$~\ab as shown in \autoref{tab:stage1_backgrounds}. 
The signal event samples were scaled to the signal process cross sections given 
by the SM cross section at LO for $e^+e^-\to ZH$, multiplied by $\mathcal{B}(H\to bs)$ 
and $\mathcal{B}(Z \to XX)$, and the integrated luminosity of $10.8$~\ab as shown 
in \autoref{tab:stage1_signal} for $\mathcal{B}(H\to bs)=0.1\%$. 
Here, $\mathcal{B}(H\to bs)$ was fixed to a specific hypothetical value to evaluate the 
expected measurement uncertainty while it was varied as a free parameter in the computation of 
the upper limit on $\mathcal{B}(H\to bs)$.

We evaluate the expected measurement uncertainty of $\mathcal{B}(H\to bs)$ in the case the branching 
ratio is large enough to be observed at the FCC-ee. To do so, we consider the case where the true value 
of the branching ratio is as follows: $\mathcal{B}(H\to bs) = 0.05\%, \, 0.10\%, \, 0.15\%, 0.30\%, \, 1.0\%$. 
The results are summarised in \autoref{tab:br_uncertainties} which additionally breaks 
down these results by assumed overall normalisation uncertainty of the signal and background cross 
sections ($0\%$, $\pm5\%$, $\pm10\%$).
From the table, we find that in case $\mathcal{B}(H\to bs) = 0.10\%$ and $\pm5\%$ overall
normalisation uncertainty, the combined-channel analysis yields a relative 
uncertainty of $\sim \pm8\%$, and the \nunubs and \qqbs channel analyses give the 
smallest relative uncertainties of $\sim \pm10\%$ among the individual channel analyses.

Important implications of this table are as follows (considering the conservative scenario 
with $\pm 10\%$ overall normalisation uncertainty of the signal and background process cross sections):

\begin{itemize}

  \item In case $\mathcal{B}(H\to bs)_{true}$ is 0.05\%, this decay mode would be observed 
        (discovered) with $8.3(=0.050/0.006)\sigma$ significance at FCC-ee(240\gev).

  \item In case $\mathcal{B}(H\to bs)_{true}$ is 0.10\%, this decay mode would be observed
        with $9.1(=0.100/0.011)\sigma$ significance at FCC-ee(240\gev).
        On the other hand, in this case, this decay mode is expected to be observed 
        with about $4\sigma$ significance at ILC(250/500/1000\gev)~\cite{Eberl:2025pjk}.

  \item In case a sizeable $\mathcal{B}(H\to bs)$ of O(0.1)\% is really observed with very 
        high significance exceeding $5\sigma$ at FCC-ee(240\gev), then it could suggest the 
        first discovery of the virtual sparticle effect of QFV SUSY (i.e. the MSSM with general QFV), 
        where $\mathcal{B}(H\to bs)$ can be as large as $\sim 0.15\%$~\cite{Eberl:2025pjk}.

  \item In case $\mathcal{B}(H\to bs)_{true}$ is 0.30\%, both the SM and the MSSM with 
        general flavour violation (GFV) (which includes the MSSM with MFV) would be excluded 
        with at least about $5.2(= (0.300 - 0.15)/0.029) \sigma$ significance 
        at FCC-ee(240\gev).

\end{itemize}

The fourth implication stems from the following argument:
$\mathcal{B}(H\to bs) \sim 0 \, (\lsim 10^{-7})$ in the SM~\cite{Bejar:2004rz, Kamenik:2023hvi}, 
$\mathcal{B}(H\to bs) \sim 0$ in the MSSM with MFV, and $\mathcal{B}(H\to bs) \lsim 0.15\%$ 
in the MSSM with GFV~\cite{Eberl:2025pjk}. 
From the combined-channel results for $\pm 10\%$ normalisation uncertainty in 
\autoref{tab:br_uncertainties}, we see that in case $\mathcal{B}(H\to bs)_{true}$ = 0.300\%, 
both the SM and the MSSM with GFV (which includes the MSSM with MFV) would be excluded with 
at least about $5.2(= (0.300 - 0.15)/0.029) \sigma$ significance 
at FCC-ee(240\gev).

We also evaluated the expected signal significance $Z$ as a function of $\mathcal{B}(H\to bs)$ 
for the expected integrated luminosity of 10.8 ab$^{-1}$ using the \texttt{Significance} 
method of the \textsc{CMS Combine} software~\cite{CMS:2024onh} applied to the BDT score 
distributions of the signal and background events remaining after all selections (i.e. the 
preselection and the further selection). \\

\begin{figure}
    \centering
    \includegraphics[width=0.65\linewidth]{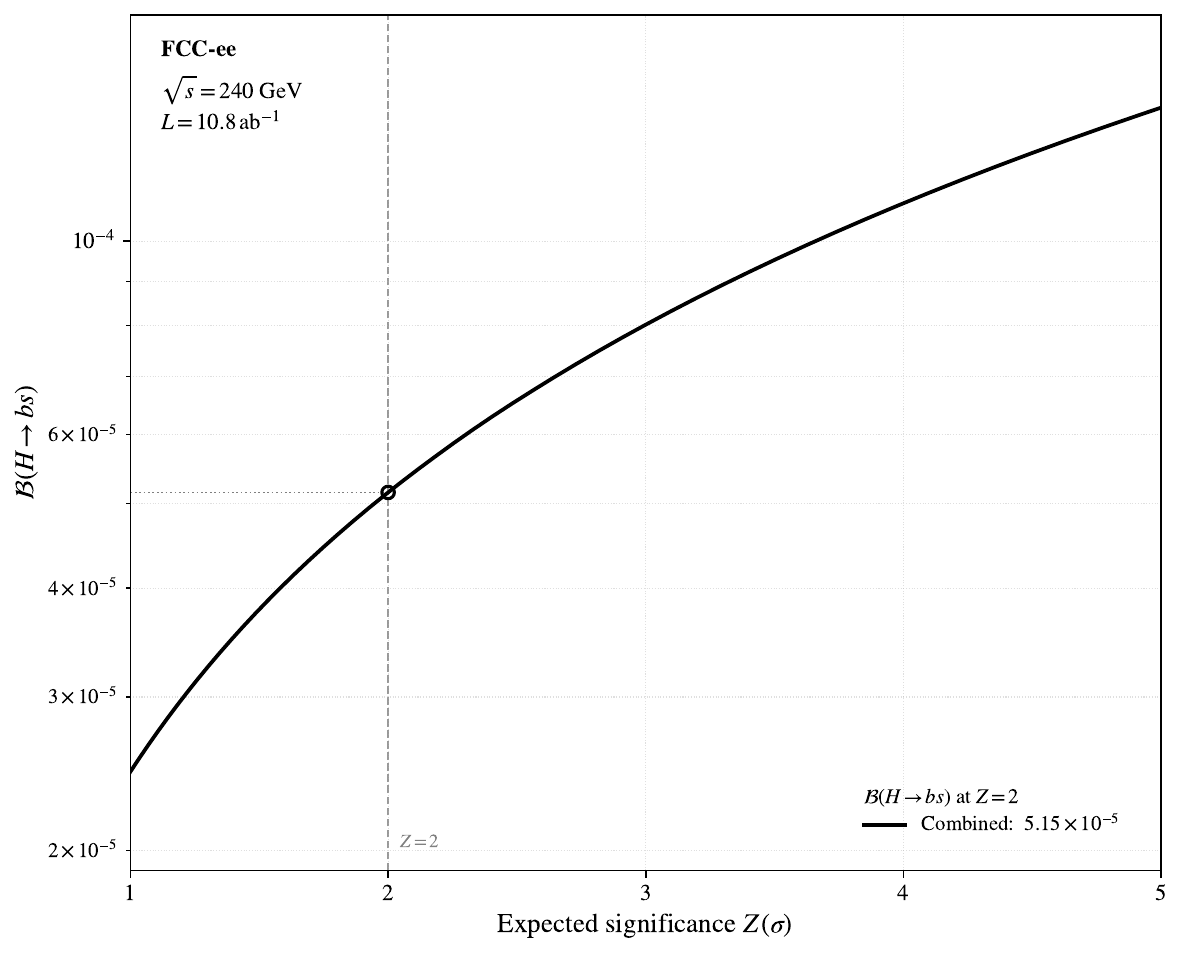}
    \includegraphics[width=0.65\linewidth]{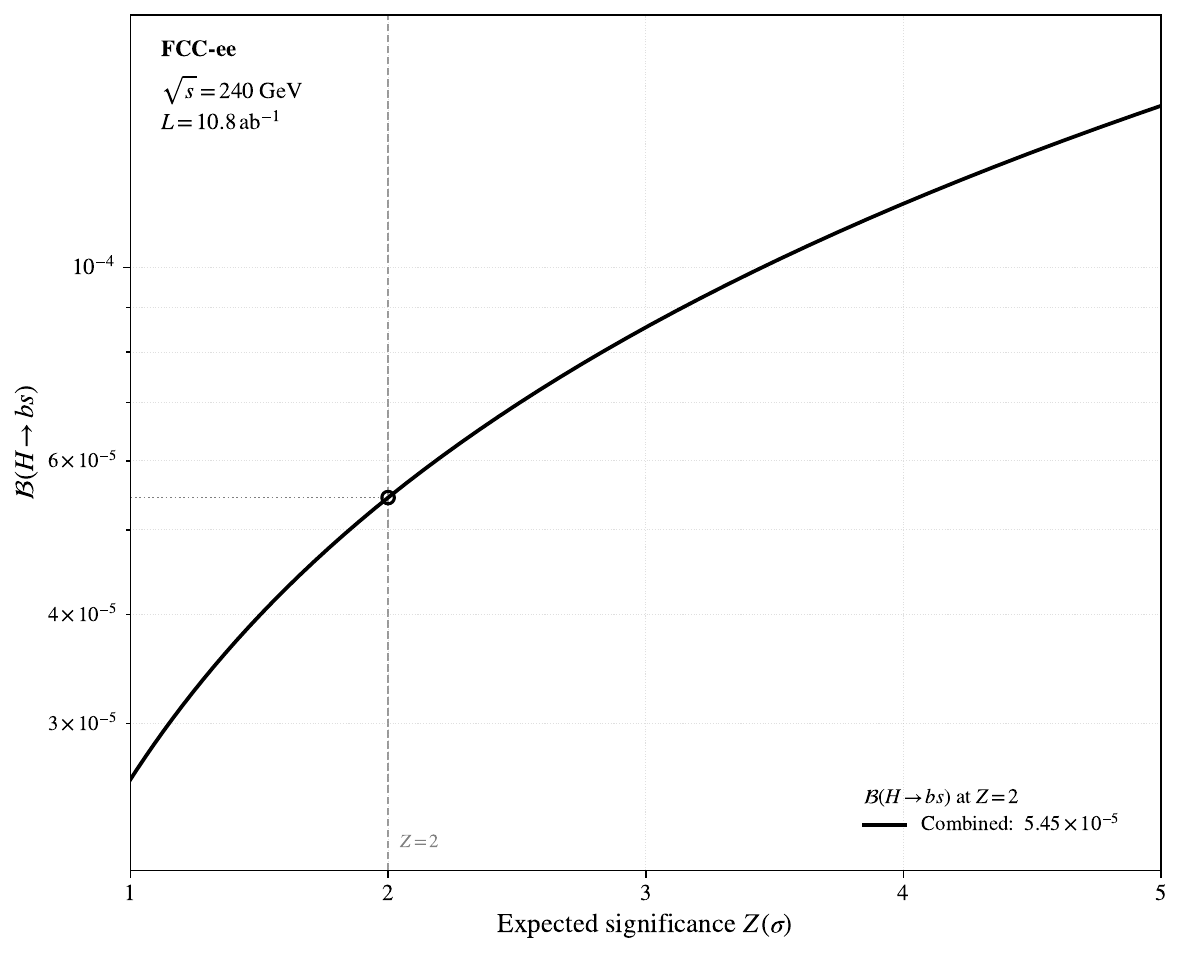}
    \caption{Expected statistical signal significance Z as a function of $\mathcal{B}(H\to bs)$ 
     for the combined signal channel analysis at FCC-ee(240~\gev) with integrated 
     luminosity of $10.8$~\ab, assuming overall normalisation uncertainty of the signal and 
     background cross sections $0\%$ (top plot) and $\pm5\%$ (bottom plot).}
     \label{fig:br_vs_significance}
\end{figure}

This is shown in \autoref{fig:br_vs_significance} for
the combined signal channel analysis. We note that this is an approximate plot since it is drawn based on the 
significance Z computed on a grid of 200 $\mathcal{B}(H\to bs)$ values between $10^{-5}$ 
and $10^{-2}$  using the \textsc{CMS Combine}~\cite{CMS:2024onh}  \texttt{Significance} method; it is nonetheless useful for deriving an approximate expected upper limit on the 
branching ratio: the expected 95\% CL upper limit can be approximately given by the 
$\mathcal{B}(H\to bs)$ value corresponding to significance $Z = 2$: 
$\mathcal{B}(H\to bs) < 5.15\,(5.45) \times 10^{-5}$ for overall normalisation uncertainty 
of the signal and background cross sections 0\% ($\pm5$\%).

We also computed the expected upper limit on $\mathcal{B}(H\to bs)$ by ``background event BDT-score 
distribution fitting method'' (instead of the $Z=2$ criterion method
shown just above) using the \texttt{AsymptoticLimits} technique~\cite{Cowan:2010js}
implemented in the \textsc{CMS Combine} software~\cite{CMS:2024onh}. For the combined analysis,
the $Z=2$ criterion method gives the upper limit of $5.15\,(5.45) \times 10^{-5}$ for 
$0\%$ ($\pm5\%$) overall normalisation uncertainty (see \autoref{fig:br_vs_significance}), 
which is slightly stronger (by about $3\%$) than the \texttt{AsymptoticLimits} result 
$5.3\,(5.6) \times 10^{-5}$ for the $0\%$ ($\pm5\%$) uncertainty (see \autoref{tab:upperlimits_master}), 
so the two methods are consistent.

\begin{figure}
    \centering
    \begin{subfigure}{0.48\linewidth}
        \centering
        \includegraphics[width=\linewidth]{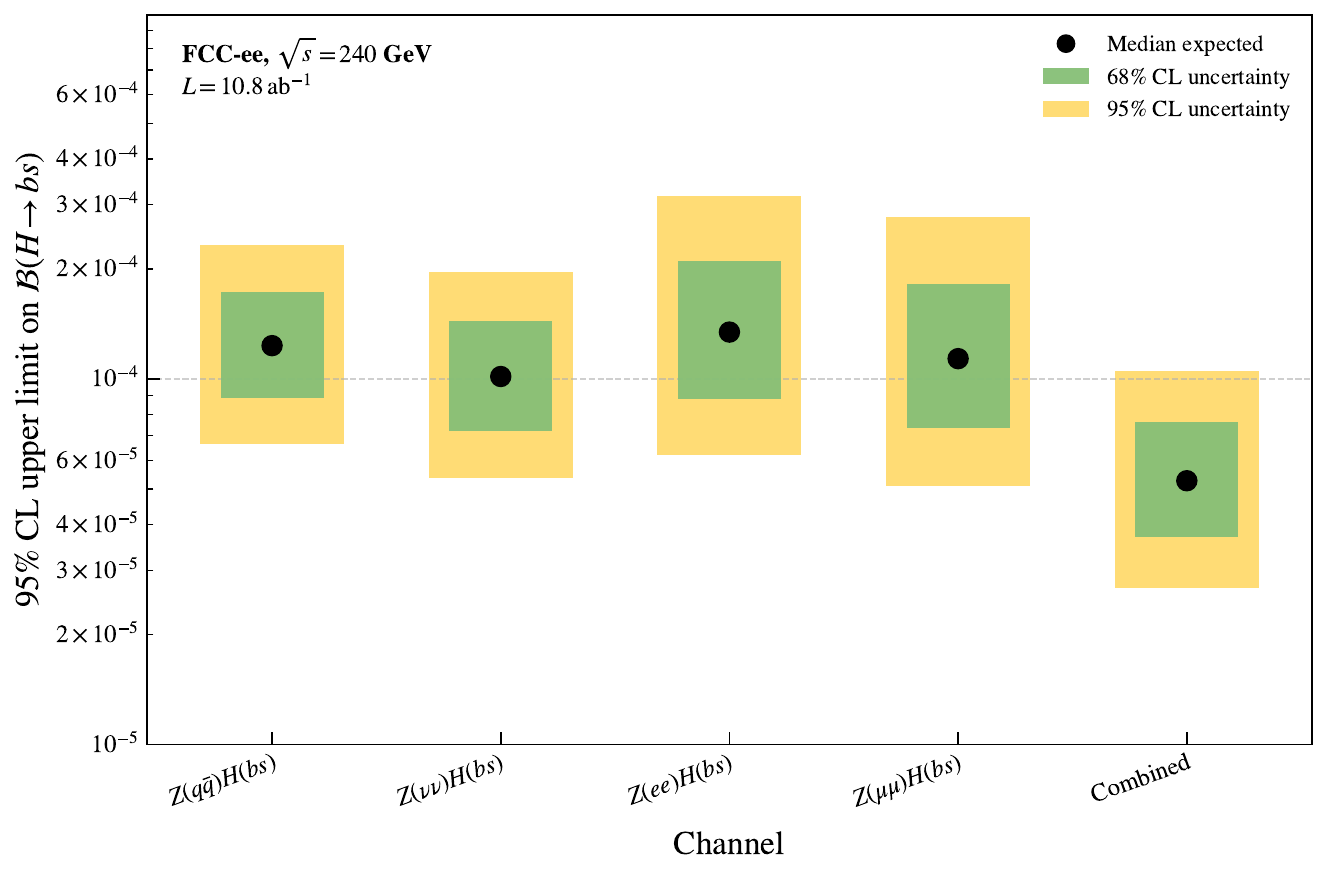}
    \end{subfigure}
    \begin{subfigure}{0.48\linewidth}
        \centering
        \includegraphics[width=\linewidth]{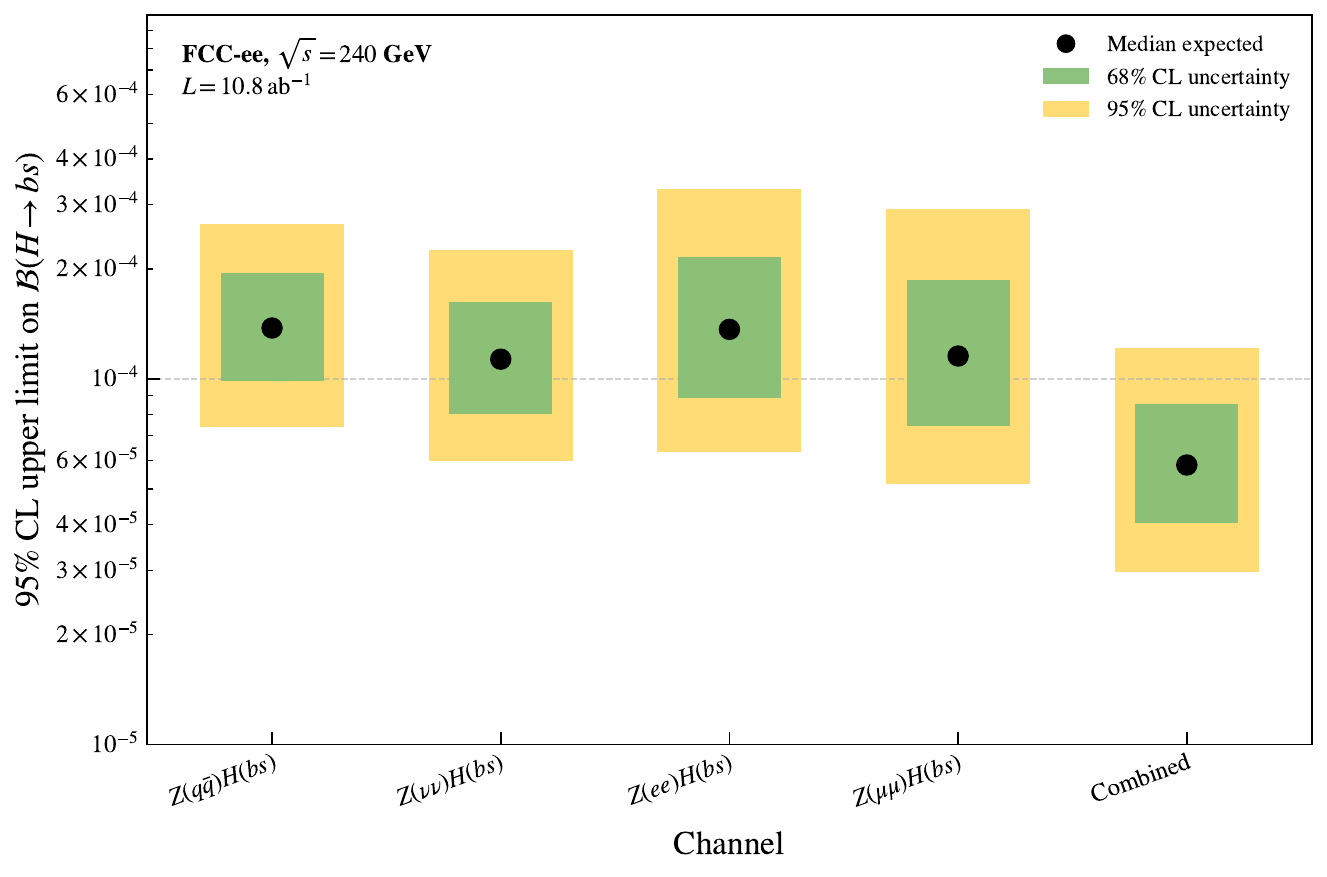}
    \end{subfigure}
    \caption{Expected 95\% CL upper limits on $\mathcal{B}(H\to bs)$ from individual
    $Z$-boson decay channel analysis and the combined analysis at FCC-ee(240\gev) with
    integrated luminosity of 10.8~\ab,  assuming overall normalisation uncertainty of 
    the signal and background cross sections $0\%$ (left) and $\pm10\%$ (right). 
    The central value denotes the expected upper limit,
    and the bands indicate the $\pm1\sigma$ (68\% CL) and $\pm2\sigma$ (95\% CL) uncertainty.
    }
    \label{fig:limits}
\end{figure}

The expected $95\%$ CL upper limits on $\mathcal{B}(H\to bs)$ obtained in this way,
assuming overall normalisation uncertainty of the signal and background cross sections 
($0\%$, $\pm5\%$, $\pm10\%$), are shown in \autoref{tab:upperlimits_master} and are 
presented graphically for the overall normalisation uncertainties of $0\%$ and $\pm10\%$ in \autoref{fig:limits}.
In case of the overall normalisation uncertainty of $\pm5\%$, 
the most sensitive individual signal channel is \nunubs (as for $0\%$ and $\pm10\%$ as well),
yielding an expected upper limit of
$1.07 \times 10^{-4}$ and combining all four channels improves this limit to $5.6
\times 10^{-5}$, an improvement of about a factor of 1.9 over the \nunubs
channel alone.

Here, we remark that in Ref.~\cite{selvaggi_2025_7xjde} they obtained the expected 
upper limit $\mathcal{B}(H\to bs) < 3.1 \times 10^{-4}$ ($95\%$ CL) from \nunubs 
channel analysis at FCC-ee(240\gev) with 10.8~\ab using the IDEA detector 
concept and the fast detector simulation framework \textsc{Delphes}. 

It is important to note that the $\mathcal{B}(H\to bs)$ upper limit observed 
at FCC-ee could constrain model parameters significantly. For example, the upper 
limit $\mathcal{B}(H\to bs)$ $< 5.6 \times 10^{-5}$ can strongly constrain the QFV
parameters of the MSSM with general QFV; see $\mathcal{B}(H\to bs)$ contour plots 
of Fig.10 in~\cite{Eberl:2025pjk}.

\begin{table}[hbp]
\raggedright
\footnotesize
\renewcommand{\arraystretch}{1.3}
\setlength{\tabcolsep}{4pt}
\caption{Expected experimental absolute $68\%$ CL (1$\sigma$) uncertainty of
 $\mathcal{B}(H\to bs)$ (\%) obtained from each channel analysis and the
 combined-channel analysis for various hypothetical true values of
 $BR=\mathcal{B}(H\to bs)$ at FCC-ee(240\gev) with the integrated luminosity
 of $10.8$~\ab, evaluated for three assumed overall normalisation uncertainty (norm. uncert.) 
 of the signal and background cross sections ($0\%$, $\pm5\%$, $\pm10\%$).}
\label{tab:br_uncertainties}
\begin{tabular}{llccccc}
\toprule
Channel & norm. uncert. & BR = 0.05\% & BR = 0.10\% & BR = 0.15\% & BR = 0.30\% & BR = 1.00\% \\
\midrule

\multirow{3}{*}{\qqbs}
 & $0\%$     & $0.050^{+0.007}_{-0.007}$ & $0.100^{+0.009}_{-0.008}$ & $0.150^{+0.009}_{-0.009}$ & $0.300^{+0.011}_{-0.011}$ & $1.000^{+0.018}_{-0.018}$ \\
 & $\pm5\%$  & $0.050^{+0.008}_{-0.007}$ & $0.100^{+0.011}_{-0.010}$ & $0.150^{+0.013}_{-0.012}$ & $0.300^{+0.020}_{-0.018}$ & $1.000^{+0.054}_{-0.051}$ \\
 & $\pm10\%$ & $0.050^{+0.009}_{-0.009}$ & $0.100^{+0.014}_{-0.013}$ & $0.150^{+0.019}_{-0.017}$ & $0.300^{+0.033}_{-0.030}$ & $1.000^{+0.102}_{-0.093}$ \\
\midrule

\multirow{3}{*}{\nunubs}
 & $0\%$     & $0.050^{+0.007}_{-0.007}$ & $0.100^{+0.009}_{-0.008}$ & $0.150^{+0.010}_{-0.010}$ & $0.300^{+0.013}_{-0.013}$ & $1.000^{+0.022}_{-0.022}$ \\
 & $\pm5\%$  & $0.050^{+0.008}_{-0.007}$ & $0.100^{+0.010}_{-0.010}$ & $0.150^{+0.013}_{-0.012}$ & $0.300^{+0.020}_{-0.019}$ & $1.000^{+0.055}_{-0.052}$ \\
 & $\pm10\%$ & $0.050^{+0.009}_{-0.008}$ & $0.100^{+0.014}_{-0.013}$ & $0.150^{+0.019}_{-0.017}$ & $0.300^{+0.033}_{-0.030}$ & $1.000^{+0.103}_{-0.093}$ \\
\midrule

\multirow{3}{*}{\eebs}
 & $0\%$     & $0.050^{+0.014}_{-0.012}$ & $0.100^{+0.018}_{-0.017}$ & $0.150^{+0.022}_{-0.020}$ & $0.300^{+0.030}_{-0.028}$ & $1.000^{+0.053}_{-0.051}$ \\
 & $\pm5\%$  & $0.050^{+0.014}_{-0.012}$ & $0.100^{+0.019}_{-0.017}$ & $0.150^{+0.023}_{-0.021}$ & $0.300^{+0.034}_{-0.031}$ & $1.000^{+0.074}_{-0.069}$ \\
 & $\pm10\%$ & $0.050^{+0.015}_{-0.013}$ & $0.100^{+0.022}_{-0.019}$ & $0.150^{+0.027}_{-0.024}$ & $0.300^{+0.043}_{-0.038}$ & $1.000^{+0.115}_{-0.103}$ \\
\midrule

\multirow{3}{*}{\mumubs}
 & $0\%$     & $0.050^{+0.013}_{-0.012}$ & $0.100^{+0.018}_{-0.016}$ & $0.150^{+0.021}_{-0.019}$ & $0.300^{+0.029}_{-0.027}$ & $1.000^{+0.051}_{-0.049}$ \\
 & $\pm5\%$  & $0.050^{+0.014}_{-0.012}$ & $0.100^{+0.018}_{-0.016}$ & $0.150^{+0.022}_{-0.020}$ & $0.300^{+0.033}_{-0.030}$ & $1.000^{+0.072}_{-0.068}$ \\
 & $\pm10\%$ & $0.050^{+0.015}_{-0.012}$ & $0.100^{+0.021}_{-0.018}$ & $0.150^{+0.026}_{-0.023}$ & $0.300^{+0.042}_{-0.038}$ & $1.000^{+0.114}_{-0.102}$ \\
\midrule

\multirow{3}{*}{\textbf{Combined}}
 & $0\%$     & $0.050^{+0.004}_{-0.004}$ & $0.100^{+0.006}_{-0.005}$ & $0.150^{+0.006}_{-0.006}$ & $0.300^{+0.008}_{-0.008}$ & $1.000^{+0.013}_{-0.013}$ \\
 & $\pm5\%$  & $0.050^{+0.005}_{-0.005}$ & $0.100^{+0.008}_{-0.007}$ & $0.150^{+0.010}_{-0.009}$ & $0.300^{+0.017}_{-0.016}$ & $1.000^{+0.052}_{-0.049}$ \\
 & $\pm10\%$ & $0.050^{+0.007}_{-0.006}$ & $0.100^{+0.012}_{-0.011}$ & $0.150^{+0.017}_{-0.015}$ & $0.300^{+0.032}_{-0.029}$ & $1.000^{+0.101}_{-0.092}$ \\

\bottomrule
\end{tabular}
\end{table}

\begin{table}[hbp]
\raggedright
\footnotesize
\renewcommand{\arraystretch}{1.2}
\setlength{\tabcolsep}{6pt}
\caption{Expected $95\%$ CL upper limits on $\mathcal{B}(H\to bs)$ from
individual $Z$-boson decay channel analysis and the combined analysis at
FCC-ee(240\gev) with integrated luminosity of 10.8~\ab, evaluated 
assuming overall normalisation uncertainty (norm. uncert.) of the signal 
and background cross sections ($0\%$, $\pm5\%$, $\pm10\%$).
The $\pm1\sigma$ and $\pm2\sigma$ uncertainty bands are also given.}
\label{tab:upperlimits_master}
\begin{tabular}{lcccc}
\toprule
Channel & norm. uncert. & Upper limit & $1\sigma$ band & $2\sigma$ band \\
\midrule

\multirow{3}{*}{\eebs}
 & $0\%$     & $1.34 \times 10^{-4}$ & [$8.8 \times 10^{-5}$, $2.10 \times 10^{-4}$] & [$6.2 \times 10^{-5}$, $3.17 \times 10^{-4}$] \\
 & $\pm5\%$  & $1.35 \times 10^{-4}$ & [$8.8 \times 10^{-5}$, $2.12 \times 10^{-4}$] & [$6.2 \times 10^{-5}$, $3.22 \times 10^{-4}$] \\
 & $\pm10\%$ & $1.37 \times 10^{-4}$ & [$8.9 \times 10^{-5}$, $2.16 \times 10^{-4}$] & [$6.3 \times 10^{-5}$, $3.30 \times 10^{-4}$] \\
\midrule

\multirow{3}{*}{\mumubs}
 & $0\%$     & $1.14 \times 10^{-4}$ & [$7.4 \times 10^{-5}$, $1.82 \times 10^{-4}$] & [$5.1 \times 10^{-5}$, $2.78 \times 10^{-4}$] \\
 & $\pm5\%$  & $1.15 \times 10^{-4}$ & [$7.4 \times 10^{-5}$, $1.83 \times 10^{-4}$] & [$5.1 \times 10^{-5}$, $2.82 \times 10^{-4}$] \\
 & $\pm10\%$ & $1.16 \times 10^{-4}$ & [$7.5 \times 10^{-5}$, $1.87 \times 10^{-4}$] & [$5.2 \times 10^{-5}$, $2.91 \times 10^{-4}$] \\
\midrule

\multirow{3}{*}{\nunubs}
 & $0\%$     & $1.02 \times 10^{-4}$ & [$7.2 \times 10^{-5}$, $1.44 \times 10^{-4}$] & [$5.4 \times 10^{-5}$, $1.96 \times 10^{-4}$] \\
 & $\pm5\%$  & $1.07 \times 10^{-4}$ & [$7.6 \times 10^{-5}$, $1.51 \times 10^{-4}$] & [$5.6 \times 10^{-5}$, $2.07 \times 10^{-4}$] \\
 & $\pm10\%$ & $1.13 \times 10^{-4}$ & [$8.0 \times 10^{-5}$, $1.63 \times 10^{-4}$] & [$6.0 \times 10^{-5}$, $2.26 \times 10^{-4}$] \\
\midrule

\multirow{3}{*}{\qqbs}
 & $0\%$     & $1.23 \times 10^{-4}$ & [$8.9 \times 10^{-5}$, $1.73 \times 10^{-4}$] & [$6.7 \times 10^{-5}$, $2.32 \times 10^{-4}$] \\
 & $\pm5\%$  & $1.30 \times 10^{-4}$ & [$9.3 \times 10^{-5}$, $1.82 \times 10^{-4}$] & [$7.0 \times 10^{-5}$, $2.44 \times 10^{-4}$] \\
 & $\pm10\%$ & $1.38 \times 10^{-4}$ & [$9.9 \times 10^{-5}$, $1.95 \times 10^{-4}$] & [$7.4 \times 10^{-5}$, $2.66 \times 10^{-4}$] \\
\midrule

\multirow{3}{*}{\textbf{Combined}}
 & $0\%$     & $5.3 \times 10^{-5}$ & [$3.7 \times 10^{-5}$, $7.6 \times 10^{-5}$] & [$2.7 \times 10^{-5}$, $1.06 \times 10^{-4}$] \\
 & $\pm5\%$  & $5.6 \times 10^{-5}$ & [$3.9 \times 10^{-5}$, $8.1 \times 10^{-5}$] & [$2.8 \times 10^{-5}$, $1.13 \times 10^{-4}$] \\
 & $\pm10\%$ & $5.8 \times 10^{-5}$ & [$4.0 \times 10^{-5}$, $8.6 \times 10^{-5}$] & [$3.0 \times 10^{-5}$, $1.22 \times 10^{-4}$] \\

\bottomrule
\end{tabular}
\end{table}

\clearpage\newpage
\section{Conclusions}\label{sec:conclusions}

We have studied the sensitivity of FCC-ee(240\gev) with integrated luminosity of 10.8~\ab 
to the QFV Higgs boson decay branching ratio $\mathcal{B}(H\to bs)$. 
We analysed the MC-generated signal event samples for four orthogonal signal channels 
$e^- e^+ \to$ \eebs, \mumubs, \nunubs, and \qqbs, where \qqbs includes \tautaubs.
The corresponding background event samples used in this analysis were produced by the FCC-ee 
Collaboration as a part of their \textsc{Winter2023} campaign~\cite{FCC_EE_IDEA_Winter2023}.
We analysed these signal and background event samples using the IDEA detector concept and the 
fast detector simulation framework \textsc{Delphes}. 
For signal event sample and background event sample, physics-motivated preselection and further selections  and then a channel-specific \textsc{XGBoost} BDT classifier were applied to enhance signal to 
background ratio efficiently. In this analysis, the \textsc{ParticleNet} 
algorithm was employed for jet-flavour tagging. 
The statistical analysis was performed using the \textsc{CMS Combine} software when we 
evaluate the expected uncertainty of $\mathcal{B}(H\to bs)$ measurement and 
the expected upper limit on $\mathcal{B}(H\to bs)$.

As for the expected uncertainty of $\mathcal{B}(H\to bs)$ measurement, 
we have found that this measurement is very powerful in testing and distinguishing models 
such as the SM and the MSSM with general QFV. 
As for the expected upper limit on $\mathcal{B}(H\to bs)$, the \nunubs channel 
analysis provides the highest sensitivity among the individual channels giving an 
expected $95\%$ CL upper limit of $1.02\,(1.13) \times 10^{-4}$ and combining all four 
channels yields an expected limit of $5.3\,(5.8) \times 10^{-5}$, assuming $0\%$ ($\pm10\%$) 
overall normalisation uncertainty of the signal and background cross sections, 
demonstrating that the FCC-ee(240~\gev) with integrated luminosity of 10.8~\ab has very strong 
sensitivity to this QFV decay mode at the $10^{-4}$--$10^{-5}$ level.
Our analysis strongly suggests that the branching ratio $\mathcal{B}(H\to bs)$ measurement 
could be an interesting and important analysis at the FCC-ee(240~\gev).

\bibliographystyle{JHEP}
\bibliography{biblio}

\end{document}